\documentclass[11pt]{article}
\usepackage[utf8]{inputenc}

\newif\ifsubmit

\submittrue

\usepackage{fullpage}
\usepackage{booktabs,array}
\usepackage{amsthm}
\usepackage{dsfont}
\usepackage{amsmath}
\usepackage{amssymb}
\usepackage{upgreek}
\usepackage{esint}
\usepackage{esvect}
\usepackage{graphicx}
\usepackage[margin=1in]{geometry}
\usepackage{bm}
\graphicspath{ {img/} }
\usepackage{mathtools}
\usepackage{mathrsfs}
\usepackage{nicefrac}
\usepackage{enumitem}
\usepackage[dvipsnames]{xcolor}
\usepackage{hyperref}
\hypersetup{
    colorlinks=true,
    linkcolor=blue,
    citecolor=violet   
    }
\usepackage[nameinlink]{cleveref}
\usepackage{array}

\usepackage[normalem]{ulem}

\usepackage{physics}
\usepackage{subcaption}

\usepackage{algorithm}
\usepackage{algpseudocode}

\newtheorem{theorem}{Theorem}

\newtheorem{proposition}[theorem]{Proposition}
\theoremstyle{definition}

\theoremstyle{definition}

\theoremstyle{definition}

\usepackage{thmtools, thm-restate}

\newcommand{\F}{\mathbb{F}}

\newcommand{\bd}[1]{\boldsymbol{#1}}

\theoremstyle{definition}

\theoremstyle{plain}

\theoremstyle{remark}

\newcommand{\supp}{\mathrm{supp}}

\title{Learning Global Message Passing for Generalized-Check Decoding of Quantum Tanner Codes} 
\author{Shuhan Zhang\thanks{University of California, San Diego, CA, U.S.A. All experiments conducted in this manuscript were conducted by the author during her internship at Fujitsu Research of America, Inc. {\tt shz091@ucsd.edu.}} \and Rutuja Kshirsagar \thanks{Fujitsu Research of America, Inc. Santa Clara, CA, U.S.A. {\tt rkshirsagar@fujitsu.com.}} \and Jiahui Liu \thanks{Fujitsu Research of America, Inc. Santa Clara, CA, U.S.A. {\tt jliu@fujitsu.com.}}}
\date{}

\begin{document}

\maketitle

\begin{abstract}
Quantum Tanner (QT) codes have a strong underlying local-code structure that can be exploited by generalized-check decoders, which decode component codes locally and perform global message passing between components. We introduce a learned generalized-check decoder that keeps the exact BCJR component decoding and learns only the global message passing rule. Under code-capacity depolarizing noise, the learned decoder improves logical error rates on QT instances where the unlearned generalized-check decoder leaves room for improvement. We further develop a training strategy that combines ordinary physical channel samples, targeted low-fault samples, and mined failures, substantially improving decoder performance in the low-error regime. Finally, we show that the learned global message passing rule used in our model exhibits strong transfer performance across QT code instances without retraining and remains advantageous under strongly biased Pauli noise.
\end{abstract}

\section{Introduction}
Quantum low-density parity-check (qLDPC) codes are one of the leading candidates for reducing qubit overhead for fault-tolerant quantum computation as they combine sparse parity checks with strong asymptotic parameters \cite{breuckmann2021qldpc,panteleev2022good}. Their practical value, however, depends not only on code construction but also on whether the associated decoding problem can be solved accurately and efficiently at relevant code sizes. Compared with classical LDPC codes, quantum decoding is further complicated by short cycles in the Tanner graph as well as error degeneracy, both of which can cause standard belief-propagation (BP) decoders to fail to converge or to converge to suboptimal estimates. More powerful BP post-processing methods can improve decoding accuracy, but typically at an additional computational cost that limits scalability \cite{poulin2008iterative,roffe2020landscape,panteleev2021finite}. Decoders utilizing properties of the underlying graph such as local structures \cite{krishna2023vidermansalgorithmquantumldpc, delfosse2021unionfinddecoderquantumldpc} as well as learning-based methods can provide good alternatives to BP-based decoders.

QT codes provide a structural advantage in this setting, as they are constructed from small local codes placed on the local views of an expanding complex. QT codes can thus achieve asymptotically constant rate and linear distance \cite{leverrier2022quantumtanner}. This local-code structure has also motivated specialized decoders. Leverrier and Zémor introduced the first provable sequential and parallel mismatch decoders \cite{leverrier2023decoding}, while more recent finite-length approaches exploit the same structure through generalized-check decoding \cite{mostad2026generalized,rapp2026sogrand}. Generalized-check decoding groups the parity checks associated with each local view into a component code, decodes the local components independently, and iteratively exchanges extrinsic information among components. Exact component processing can be
implemented using BCJR \cite{bahl1974bcjr,mostad2026generalized}, while soft-output guessing random additive noise decoding (SOGRAND) \cite{rapp2026sogrand} provides a lower-complexity alternative based on guessing likely local error patterns. This decomposition makes the global message passing stage a natural target for learning.

It has also been shown that learning-based approaches can improve message-passing based decoders for qLDPC codes. Neural BP (NBP) retains the structure of the BP equations while learning the parameters within their update rules \cite{liu2019neuralbp,miao2025quaternary}, while GNN decoders, including those of Ninkovi ć et al. \cite{ninkovic2024gnn} and Astra \cite{maan2025astra}, learn message-update rules directly on the Tanner graph. In particular, Astra demonstrates transferability across code sizes within a code family. These results suggest that learning is especially well suited to improving iterative coordination on sparse decoding graphs.

Motivated by these observations, we combine the local component decoder with learned global message passing. We keep the local component decoders fixed and learn only how information is exchanged among components. This design preserves the exactness and structure of local decoding while allowing the model to improve global coordination. The learned model is initialized so that, before training, it exactly reproduces the unlearned (vanilla) generalized-check decoder. This provides a controlled architectural comparison, as any improvement after training can be attributed to learning the global message passing rule. 

Our main benchmarks use the published $[[144,12,11]]$, $[[200,10,10]]$, and $[[250,10,15]]$ QT instances, with $[[72,14,4]]$ included as a smaller source code for transfer experiments. The $[[72,14,4]]$, $[[200,10,10]]$, and $[[250,10,15]]$ instances are the dihedral-group constructions of Radebold et al. \cite{radebold2025explicit}, whereas the $[[144,12,11]]$ instance was obtained from Leverrier, Rozendaal, and Zémor \cite{leverrier2025small}. Experimentally, the amount of learnable headroom is code-dependent. On the $[[144, 12, 11]]$ instance the vanilla generalized-check decoder is already sufficiently strong that learning produces very little improvement. On $[[200, 10, 10]]$ a clear gain appears, and on $[[250, 10, 15]]$ the advantage is larger.

We then shift our focus to the distribution of samples used to train this global update. Sampling a physical error rate, $p$ from a broad interval and then drawing channel errors is natural for evaluation, but it can provide a poorly targeted training signal. At low physical error rate, logical failure is controlled by the lowest fault weights that the starting decoder does not already solve. We therefore combine two complementary mechanisms: fault-weight-aware sampling, which deliberately increases the representation of this unresolved fault-weight regime, and failure mining, which further emphasizes error patterns that are actually misdecoded by the current decoder. The resulting enriched set of training samples is mixed with ordinary channel samples so that improved low-weight performance does not come at the cost of severe specialization at higher noise. This idea is related in spirit to curriculum learning and hard-example mining \cite{bengio2009curriculum,shrivastava2016ohem}, but in our case the notion of hardness is defined operationally by the decoder's fault-weight-resolved failure profile.

Our \emph{main contributions} are as follows:
\begin{enumerate}
    \item \textbf{Learned global message passing over generalized checks.} We introduce a GNN-based outer loop that keeps the generalized-check component decoder fixed and learns only the global message passing among different components. A baseline-equivalent initialization exactly recovers the vanilla generalized-check decoder. Across the tested code sizes, our learned outer loop outperforms its vanilla counterpart, with clearer gains on the $[[200, 10, 10]]$ and $[[250, 10, 15]]$ instances than on $[[144,12,11]]$.
    \item \textbf{Training beyond the physical noise distribution.} We show that the physical error channel does not provide the most effective training distribution for a learned decoder. A controlled mixture of ordinary physical channel samples, targeted low-fault samples, and mined failures reduces the critical low-weight failure rate by approximately 6.2× on $[[200, 10, 10]]$ while avoiding the stronger high-noise penalty of pure sparse-hard training.
    \item \textbf{Cross-size transfer and controlled benchmarking.} We show that our learned decoder trained on one code size transfers across sizes in both the smaller-to-larger and larger-to-smaller directions. In a five-decoder benchmark including BP+OSD, BP+SSF, SOGRAND with vanilla outer loop (SOGRAND+vanilla), BCJR with vanilla outer loop (BCJR+vanilla), and BCJR with learned mixed-training outer loop (BCJR+learned), the deployed learned decoder is strongest on the $[[200, 10, 10]]$ and $[[250, 10, 15]]$ instances and ties the already-strong vanilla BCJR decoder on $[[144, 12, 11]]$.
    \item \textbf{Robustness to biased Pauli noise.} We evaluate the mixed-trained decoder under biased Pauli noise without retraining. The learned decoder maintains its improvement under this biased noise model, providing evidence that the learned global update is robust to changes in the physical error channel.
\end{enumerate}
The results of our experiments demonstrate that generalized checks provide strong local decoding, learning improves the remaining global coordination, and the training distribution determines which residual failure modes are corrected. Final performance is measured by logical error rate (LER) under the physical channel, while fault-weight-resolved analysis identifies the source of the gains.

The remainder of the paper is organized as follows. \Cref{sec:bkg} reviews the relevant background on CSS and quantum Tanner codes, conventional decoders, and learned decoding methods. \Cref{sec:gcheck} reviews generalized-check decoding framework and formulates
the local and global decoding stages. \Cref{sec:learned} presents the learned global message passing architecture and its baseline-equivalent initialization. \Cref{sec:training-dist} develops the fault-weight-aware and failure-guided training strategies. \Cref{sec:experiments} describes the experimental setup and evaluation protocol. \Cref{sec:results} presents the results on learned global updates, training-distribution
effects, cross-code transfer, robustness to biased Pauli noise, and decoder benchmarks. \Cref{sec:conclusion} summarizes the main conclusions and future directions.

\section{Background and related work}\label{sec:bkg}
This section summarizes the background needed for the rest of the paper. We assume familiarity with the stabilizer formalism \cite{gottesman1997stabilizer}, classical linear codes, Tanner graphs, and standard BP decoding \cite{gallager1962ldpc}. The material specific to Calderbank--Shor--Steane (CSS) codes, quantum Tanner codes, generalized-check decoding, and the decoder variants used in our experiments is reviewed below. \Cref{sec:bkg:css} introduces CSS codes, syndrome decoding and degeneracy, the quantum Tanner code construction, and the four code instances used in our experiments. \Cref{sec:bkg:baselines} reviews BP with order-statistics decoding (BP+OSD), BP with small-set flip (BP+SSF), and generalized-check decoding with BCJR and SOGRAND component decoders, which forms the basis of our method. Finally, \Cref{sec:bkg:learned} reviews learned qLDPC decoders and situates our approach within this broader literature.

\subsection{CSS codes and quantum Tanner codes}\label{sec:bkg:css}
A stabilizer code encodes a logical subspace as the simultaneous $+1$ eigenspace of an abelian subgroup of the $n$-qubit Pauli group \cite{gottesman1997stabilizer}. CSS codes specialize this construction by separating the stabilizer generators into $X$-type and $Z$-type operators \cite{calderbank1996good,steane1996error}. In binary form, an $n$-qubit CSS code with $m_X$ $X$-type generators and $m_Z$ $Z$-type generators is specified by parity-check matrices
\[
H_X\in\F_2^{m_X\times n},
\qquad
H_Z\in\F_2^{m_Z\times n},
\]
which satisfy the commutation condition
\[
H_X H_Z^{\mathsf T}=0 \pmod 2.
\]
For either CSS sector, decoding reduces to a binary syndrome-decoding problem: given a parity-check matrix $H\in\F_2^{m \times n}$, a syndrome $\bd s \in\F_2^m$, and channel information about an unknown error $\bd e\in\F_2^n$, find a correction $\hat {\bd e}$ satisfying
\[
H\hat {\bd e}=\bd s.
\]

Syndrome consistency alone is not sufficient for successful quantum decoding. Errors that differ by a stabilizer act identically on the encoded information, so a correction $\hat {\bd e}$ succeeds only when the residual $\bd e+\hat {\bd e}$ is a stabilizer. Although a syndrome-consistent residual has zero syndrome, it may still implement a nontrivial logical operator and therefore cause a logical failure. The decoder must thus identify the correct logical equivalence class rather than recover the exact physical error. This degeneracy distinguishes quantum decoding from classical codeword recovery and contributes to the suboptimality of naive BP \cite{poulin2008iterative}.

Quantum Tanner codes were introduced by Leverrier and Z\'emor as a qLDPC construction that combines small classical local codes with the geometry of a left--right Cayley complex \cite{leverrier2022quantumtanner}. At a high level, qubits participate in overlapping local views, and each view imposes a structured collection of constraints inherited from the local codes. With suitable expansion and local-code robustness, the construction yields asymptotically good quantum codes with constant rate and linear distance. In the decoding formulation used below, the parity-check constraints associated with each local view are grouped into generalized checks.

\paragraph{Explicit quantum Tanner codes instances.} 
The asymptotic guarantees above require large expanding complexes, but the construction also yields small explicit QT codes. All experiments in this paper use four small explicit QT instances: the $[[72,14,4]]$, $[[200,10,10]]$, and $[[250,10,15]]$ codes are the dihedral-group constructions of Radebold, Bartlett, and Doherty \cite{radebold2025explicit}, and the $[[144,12,11]]$ code is obtained by Leverrier, Rozendaal, and Z\'emor from left--right Cayley complexes of small groups \cite{leverrier2025small}. The details are listed in \Cref{tab:instances}.

\subsection{Baseline decoders} \label{sec:bkg:baselines}
BP is the standard message-passing algorithm for sparse factor graphs and underlies many classical LDPC decoders \cite{gallager1962ldpc}. Variable and check nodes iteratively exchange likelihood information until the resulting hard decision satisfies the measured syndrome or the decoder reaches its iteration limit. For qLDPC codes, however, short cycles in the Tanner graph and error degeneracy weaken the tree-like assumptions underlying BP. As a result, ordinary BP may oscillate, fail to converge, or return a correction in the wrong logical class \cite{poulin2008iterative}. Therefore, ractical qLDPC decoders often supplement BP with a post-processing stage.

A widely used finite-length baseline is BP+OSD. OSD uses the soft reliabilities produced by BP to rank error locations and reprocess a small set of candidate corrections beyond the initial hard decision \cite{fossorier1995osd}, and it is invoked when BP alone fails to produce a satisfactory correction. BP+OSD is broadly applicable across qLDPC families and can reduce LER by orders of magnitude relative to BP alone on finite-length instances \cite{panteleev2021finite,roffe2020landscape}. Its main drawback for our purposes is that the OSD stage uses comparatively expensive linear-algebraic processing and does not exploit the local component-code structure of QT codes.

SSF is a different type of decoder originally developed for quantum expander and hypergraph-product (HGP) codes. SSF applies local flips supported on stabilizer generators and admits correction guarantees under suitable expansion conditions \cite{leverrier2015expander}. However, pure SSF can be numerically weaker at moderate code sizes, while hybrid BP+SSF schemes can improve its practical performance \cite{grospellier2021hardsoft}. We therefore include BP+SSF as a non-neural baseline in the final benchmark, while noting that its theoretical guarantees do not necessarily translate into optimal finite-length performance on the QT instances studied here.

Generalized-check decoding of QT codes is the method most relevant to our work and provides the architectural foundation for our decoder \cite{bahl1974bcjr,mostad2026generalized}. It contains two stages. First, parity checks associated with a common local view are grouped into a generalized check, and the corresponding component codes are decoded using a soft-input soft-output (SISO) decoder. In this stage, exact maximum-a-posteriori (MAP) component processing can be implemented using BCJR \cite{bahl1974bcjr}, while SOGRAND provides a lower-complexity alternative based on guessing likely local error patterns \cite{rapp2026sogrand}. Second, extrinsic information is exchanged globally among component codes. By enforcing the local check constraints jointly rather than through separate scalar belief-propagation updates, generalized-check decoding can substantially improve finite-length performance. A more detailed review of 
the local component decoder and vanilla global message passing rule is provided in \Cref{sec:gcheck}.

\subsection{Learned iterative decoders}\label{sec:bkg:learned}
Machine learning can be incorporated into a qLDPC decoder at several different structural levels.  First, some approaches learn a direct map from syndrome information to a correction or logical class, particularly for topological codes. Early neural and probabilistic decoders already demonstrated that such maps can be learned from data \cite{torlai2017neural,krastanov2017deep}, and subsequent work has explored increasingly scalable recurrent, convolutional, and transformer-style architectures.

Second, other approaches preserve the conventional BP structure while learning selected parts of the iterative process. NBP originated in classical decoding by replacing fixed BP coefficients with trainable weights \cite{nachmani2016learning}. Liu and Poulin adapted this idea to quantum codes with a loss tailored to degeneracy \cite{liu2019neuralbp}, and later work extended NBP to quaternary messages and overcomplete check matrices \cite{miao2025quaternary}. Related approaches keep BP as the principal decoder but learn how it can be assisted: the feedback GNN of Gong, Cammerer, and Renes uses information from an unsuccessful BP run to refine the prior supplied to a subsequent run \cite{gong2024feedbackgnn}, while reinforcement-learning approaches optimize the scheduling of otherwise standard BP updates \cite{moradi2026rlbp,moradi2026listsequential}. In these methods, learning modifies parameters, priors, or schedules while substantial hand-designed BP structure is retained.

Third, a separate class of methods learns the message passing rule itself. Ninkov\'c \emph{et al.} proposed an end-to-end GNN decoder operating on qLDPC Tanner graphs \cite{ninkovic2024gnn}. Maan and Paler's Astra decoder likewise learns shared local message and state-update functions with recurrent hidden states, and demonstrates transfer across code distances for surface and bivariate-bicycle codes \cite{maan2025astra}. These architectures instantiate the broader neural message passing paradigm where local functions are shared across a graph and iterated to propagate information \cite{gilmer2017mpnn}. Such parameter sharing is especially attractive for decoding because the number of learned parameters need not grow with the code size.

Our method differs from these approaches primarily in the structural level at which learning is introduced. The generalized-check decoder already provides a strong solver for each local QT component code, so we do not ask a neural network to relearn this local decoding problem. Instead, each generalized check remains a fixed BCJR SISO module, and the learned model acts only on the global exchange of the soft information between overlapping components. Thus the learned updates operate between higher-level generalized-check components rather than replacing their internal component-code decoder. The learned outer loop is initialized to reproduce the vanilla generalized-check decoder exactly and is evaluated with a matched iteration budget, allowing improvements to be attributed specifically to the learned global coordination rule rather than to a different local decoder or a larger iteration budget.

\section{Review of Generalized-Check Decoding and Problem Formulation}
\label{sec:gcheck}

This section reviews generalized-check decoding, including the grouping of parity checks into component codes, local soft-input soft-output (SISO) decoding, and the vanilla global message-passing update.

\subsection{Generalized-check representation and local SISO decoding}
\label{sec:gcheck:qt}

Consider one CSS sector with parity-check matrix $H\in\F_2^{m\times n}$ and syndrome $\bd s\in\F_2^m$. For a positive integer $k$, let $[k]=\{1,\dots,k\}$. We write $H_{i,:}$ for the $i$-th row of $H$, $\supp(H_{i,:})$ for its support, and $H[R,Q]$ for the submatrix restricted to rows $R$ and columns $Q$.

Generalized-check decoding groups the rows of $H$ into component codes. Let
\[
    [m]=\bigsqcup_{c\in\mathcal G}R_c,
\]
where $R_c\subseteq[m]$ contains the parity checks assigned to component $c$ and $\mathcal G$ indexes the components. For each component, define
\begin{equation}
    Q(c)=\bigcup_{i\in R_c}\supp(H_{i,:}),
    \qquad
    \mathsf H_c=H[R_c,Q(c)]\in\F_2^{m_c\times n_c},
    \qquad
    \bd s_c=\bd s[R_c]\in\F_2^{m_c},
    \label{eq:grouping}
\end{equation}
where $m_c=|R_c|$ and $n_c=|Q(c)|$. Here $Q(c)$ is the local qubit set, $\mathsf H_c$ is the local parity-check matrix, and $\bd s_c$ is the corresponding local syndrome.

Throughout most of the paper, $m$ denotes the number of parity checks in the fixed CSS sector and $n$ the number of qubits. The physical error in that sector is $\bd e\in\F_2^n$, with syndrome $\bd s=H\bd e$. For any vector $\bd x$, $\bd x[R]$ denotes its restriction to coordinates in $R$.

A local error pattern $\bd w\in\F_2^{n_c}$ is syndrome consistent when
\[
    \mathsf H_c\bd w=\bd s_c.
\]

The resulting \emph{reduced Tanner graph} has qubits as variable nodes and components in $\mathcal G$ as generalized-check nodes, with an edge $(v,c)$ whenever $v\in Q(c)$. For QT codes, this partition is naturally defined by the vertex-local views: each component corresponds to one local view. Each qubit belongs to exactly two such components in a given CSS sector, so the reduced Tanner graph has variable degree two and a turbo-like message-passing structure \cite{pyndiah}.

Each generalized check is decoded locally using a soft-input soft-output (SISO)
component decoder. All messages are log-likelihood ratios (LLRs), with a
positive value favoring the bit value $0$: we write
$\lambda_v=\log\bigl(\Pr(e_v=0)/\Pr(e_v=1)\bigr)$ for the channel prior at qubit
$v$, and
\[
    \bd\Gamma_c=\bigl(\Gamma_{v\to c}\bigr)_{v\in Q(c)}
\]
for the incoming variable-to-component LLRs, so that $\Gamma_{v\to c}>0$ favors
$e_v=0$. The vector $\bd\Gamma_c$ specifies a product measure over local
patterns,
\begin{equation}
    \Pr(\bd w\mid\bd\Gamma_c)
    \;\propto\;
    \prod_{v\in Q(c)}e^{-w_v\Gamma_{v\to c}},
    \label{eq:local-prior}
\end{equation}
under which each coordinate is independently $1$ with odds $e^{-\Gamma_{v\to c}}$.
The component reasons over all local patterns satisfying
$\mathsf H_c\bd w=\bd s_c$, i.e.\ it conditions \Cref{eq:local-prior} on the
local syndrome constraint, and returns the \emph{bitwise a-posteriori} (APP)
LLR
\begin{equation}
\begin{gathered}
    \Lambda^{\mathrm{APP}}_{c,v}
    =
    \log\frac{\Pr\!\left(w_v=0\mid\mathsf H_c\bd w=\bd s_c,\;\bd\Gamma_c\right)}
             {\Pr\!\left(w_v=1\mid\mathsf H_c\bd w=\bd s_c,\;\bd\Gamma_c\right)},
    \\[6pt]
    \Pr\!\left(w_v=b\mid\mathsf H_c\bd w=\bd s_c,\;\bd\Gamma_c\right)
    =
    \frac{\displaystyle\sum_{\substack{\bd w:\;\mathsf H_c\bd w=\bd s_c\\ w_v=b}}
          \exp\Bigl(-\!\!\sum_{u\in Q(c)}\!\!w_u\Gamma_{u\to c}\Bigr)}
         {\displaystyle\sum_{\bd w:\;\mathsf H_c\bd w=\bd s_c}
          \exp\Bigl(-\!\!\sum_{u\in Q(c)}\!\!w_u\Gamma_{u\to c}\Bigr)} .
\end{gathered}
    \label{eq:local-app}
\end{equation}
The quantity is \emph{bitwise} in the sense that it is the marginal of a single
coordinate $w_v$, obtained by summing over all syndrome-consistent completions
of the remaining $n_c-1$ coordinates, rather than the posterior of an entire
local pattern.

The information returned to variable $v$ is the corresponding extrinsic LLR
\begin{equation}
    \Delta_{c\to v}
    =
    \Lambda^{\mathrm{APP}}_{c,v}
    -
    \Gamma_{v\to c}.
    \label{eq:extrinsic}
\end{equation}
so that the variable's own incoming evidence is not immediately fed back to it.
The generalized-check component is therefore a SISO map 
\begin{equation}
    \bigl(\mathsf H_c,\bd s_c,\bd\Gamma_c\bigr)
    \longmapsto
    \bd\Delta_c,
    \label{eq:siso-map}
\end{equation}
where $\bd\Delta_c=\bigl(\Delta_{v\to c}\bigr)_{v\in Q(c)}$. 

Given that the reduced Tanner graph has variable degree two, the outgoing message
of \Cref{eq:extrinsic} is passed directly to the unique other component
$c'\ni v$, which receives
\begin{equation}
    \Gamma_{v\to c'}=\lambda_v+\Delta_{c\to v}.
    \label{eq:vanilla-global}
\end{equation}

The sum in \Cref{eq:local-app} is evaluated exactly with the BCJR algorithm \cite{bahl1974bcjr} on the syndrome trellis of the local code, following \cite{mostad2026generalized}. Ordering the qubits in $Q(c)$ as $u_1,\dots,u_{n_c}$ and denoting the corresponding columns of $\mathsf H_c$ by $\bd h_{u_i}$, the trellis state after $j$ qubits is the partial syndrome
\[
\bd\sigma_j=\sum_{i\le j} w_{u_i}\bd h_{u_i}\in\F_2^{m_c},
\]
so each stage contains at most $2^{m_c}$ states. For qubit $u_{j+1}$, the branches $w_{u_{j+1}}=0$ and $1$ have weights $1$ and $e^{-\Gamma_{u_{j+1}\to c}}$, respectively, with the latter updating the state by $\bd h_{u_{j+1}}$. Paths from $\bd 0$ to $\bd s_c$ are therefore in one-to-one correspondence with local patterns satisfying $\mathsf H_c\bd w=\bd s_c$, with path weights equal to the unnormalized probabilities in \Cref{eq:local-prior}. Standard forward--backward recursions then give the marginals in \Cref{eq:local-app}. We implement these recursions in the log domain using $\max^\star(a,b)=\log(e^a+e^b)$, which is numerically stable and differentiable in $\bd\Gamma_c$. The cost is $O(n_c2^{m_c})$ per component per iteration; for our instances this corresponds to $16$, $64$, and $512$ trellis states for the $(18,4)$, $(25,6)$, and $(36,9)$ local codes, respectively (\Cref{tab:instances}).

SOGRAND provides an approximate alternative to the same local APP computation by searching likely error patterns in decreasing order of probability \cite{rapp2026sogrand}. Each candidate is tested for consistency with the local syndrome, and consistent candidates contribute to the posterior according to their likelihood under the soft inputs $\bd\Gamma_c$. The contribution of unsearched patterns is estimated to account for the probability mass omitted when the search is truncated. Unlike BCJR, SOGRAND does not require an explicit trellis and can be applied whenever syndrome consistency can be checked efficiently.

The two methods therefore trade exactness against computational effort. BCJR has a fixed cost of $O(n_c2^{m_c})$ for every component update, independent of the input reliability. SOGRAND instead has adaptive cost: relatively few candidates may be sufficient when the incoming messages are reliable, while more queries are required when many error patterns remain plausible. In this work we use BCJR because it provides exact local APPs and is differentiable in its inputs, allowing gradients to pass through the fixed local decoder while learning only the global message-passing stage.

\subsection{Vanilla global message passing}
\label{sec:gcheck:vanilla}

We next review the unlearned vanilla global update used as the reference point for our method.  Let $c$ and $c'$ be the two generalized-check components incident to qubit $v$. For each edge $(v,c)$ of the reduced Tanner graph, $\Gamma_{v \to c}^0$ is the initial LLR message sent from qubit $v$ to component $c$, and $\Gamma_{v \to c}^t$ is the message sent in iteration $t$. $\Delta^t_{c \to v}$ is the extrinsic LLR returned by component $c$ to qubit $v$ in iteration $t$, computed as in \Cref{eq:extrinsic}. $\Lambda^t_{v}$ is the resulting APP LLR of qubit $v$ after iteration $t$. The vanilla binary generalized-check outer loop consists of 
\begin{align}
    \Gamma^{0}_{v\to c} &= \lambda_v ,\label{eq:v-init}\\
    \bd{\Delta}^{t}_c &= \mathrm{SISO} \bigl(\mathsf H_c,
            \boldsymbol{s}_c,
            \boldsymbol{\Gamma}^{t-1}_c \bigr),\label{eq:v-siso}\\
    \Lambda^t_v &=\lambda_v + \Delta^t_{c\to v} + \Delta^t_{c'\to v}, \label{eq:v-app}\\
    \Gamma^t_{v\to c} &= \Lambda^t_v - \Delta^t_{c\to v}.
    \label{eq:v-ext}
\end{align}
Because each qubit has degree two, the last two equations reduce to
\begin{equation}
    \Gamma^t_{v\to c} = \lambda_v + \Delta^t_{c'\to v},
    \label{eq:relay}
\end{equation}
which is \Cref{eq:vanilla-global} applied at every iteration. Thus, in the vanilla rule, the variable node acts as a relay: it sends one component the channel prior plus the extrinsic information returned by the other component. This is the standard turbo-style extrinsic schedule on the reduced Tanner graph \cite{pyndiah, rapp2026sogrand}.

At iteration $t$, the hard decision is
\[
    \hat e^t_v = \mathbf 1[\Lambda^t_v<0],
\]
and the decoder stops when
\[
    H\hat{\boldsymbol e}^{\,t} = \boldsymbol{s}
\]
or when the iteration budget $T$ is exhausted. 

\subsection{Decoding objective and evaluation methods}
\label{sec:gcheck:objective}

We evaluate decoding by logical success rather than exact recovery of the sampled physical error. Let $L\in\mathbb F_2^{k\times n}$ contain representative logical operators of the opposite Pauli type, and define the residual error as $\bd r=\bd e+\hat{\bd e}$. A decoded CSS sector fails if the correction is not syndrome consistent, $\mathsf H\hat{\bd e}\neq\bd s$, or if the residual has nontrivial logical action, $L\bd r\neq\bd 0$. Equivalently, the sector succeeds when the residual is a stabilizer.

A full decoding shot fails if either CSS sector fails. Our primary performance metric is the logical error rate,
\begin{equation}
    \mathrm{LER}_\theta(p)
    =
    \Pr(\mathrm{fail}\mid p;\theta),
    \label{eq:ler}
\end{equation}
where $p$ is the physical error rate and $\theta$ denotes the decoder parameters.

To resolve which fault weights contribute to the LER, let $F$ denote the number of physical errors, let $\lambda(p)$ denote the channel-prior LLR at physical error rate $p$ (\Cref{eq:experimental-channel-llr}), and define
\begin{equation}
    q_f(p;\theta)
    =
    \Pr(\text{logical failure}\mid F=f,\lambda=\lambda(p);\theta).
\end{equation}
Under independent depolarizing noise, $F\sim\mathrm{Binomial}(n,p)$, so
\begin{equation}
    \mathrm{LER}_\theta(p)
    =
    \sum_{f=0}^{n}
    \binom{n}{f}p^f(1-p)^{n-f}
    q_f(p;\theta).
    \label{eq:qf-decomp}
\end{equation}
Thus, $\mathrm{LER}_\theta(p)$ measures deployment-level performance, while $q_f(p;\theta)$ resolves that performance by fault weight. We use this decomposition in \Cref{sec:training-dist:limits} to motivate fault-weight-aware training and in \Cref{sec:exp:metrics} to construct the low-$p$ rare-event estimator.

\section{Learned global message passing}
\label{sec:learned}
Our decoder keeps the exact component SISO map defined in \Cref{sec:gcheck:qt} fixed and learns only the global message passing. The vanilla global updates in \Cref{eq:v-app,eq:v-ext} form the baseline of the learned parameterization, which is initialized so that the untrained model exactly reproduces the vanilla decoder.
\subsection{Architecture}
\label{sec:learned:architecture}
For each qubit $v$, let $c$ and $c'$ denote its two incident generalized-check components. In addition to the scalar LLR messages, the learned decoder maintains a recurrent hidden state 
\[
    \boldsymbol h_v^t\in\mathbb R^d,
    \qquad
    \boldsymbol h_v^0=\boldsymbol 0,
\]
which is updated during decoding and is not itself a trainable parameter.

The trainable parameters are 
\begin{equation}
    \Theta=\left\{
        \theta_\phi,\theta_g,\theta_r,
        \{w_t,u_t\}_{t=1}^{T}
    \right\},
    \label{eq:trainable-params}
\end{equation}
where $\phi_{\theta_\phi}$ is a message-combiner multilayer perceptron (MLP), $g_{\theta_g}$ is a gated recurrent unit (GRU), $r_{\theta_r}$ is a posterior residual head, and $w_t, u_t$ are iteration-dependent scalars. The neural parameters are shared across all qubits, but \(\boldsymbol m_v^t,\boldsymbol h_v^t,\Lambda_v^t\), and
\(\Gamma_{v\to c}^t\) are runtime quantities produced by the decoder. Because the learned functions are shared and do not use absolute qubit identities, the parameterization is independent of code size and can be applied to other QT instances.

At iteration $t$, the fixed component decoder first computes
\[
\bd{\Delta}^{t}_c = \mathrm{SISO} \bigl(\mathsf H_c,
            \boldsymbol{s}_c,
            \boldsymbol{\Gamma}^{t-1}_c \bigr).
\]
The two extrinsic messages $\Delta_{c\to v}^t$ and $\Delta_{c'\to v}^t$ incident to $v$ are combined with the channel prior $\lambda_v$ and a normalized iteration encoding
\[
    \rho_t=\frac{t}{T}
\]
through the message-combiner MLP $\phi_{\theta_\phi}$,
\begin{equation}
    \boldsymbol m_v^t
    =
    \phi_{\theta_\phi}
    \!\left(
        \Delta_{c\to v}^t,
        \Delta_{c'\to v}^t,
        \lambda_v,
        \rho_t
    \right).
    \label{eq:learned-combiner}
\end{equation}
The recurrent state is then updated by
\begin{equation}
    \boldsymbol h_v^t
    =
    g_{\theta_g}
    \!\left(
        \boldsymbol h_v^{t-1},
        \boldsymbol m_v^t,
        \lambda_v,
        \chi_v
    \right),
    \label{eq:learned-gru}
\end{equation}
where $\chi_v$  denotes the local CSS-sector flag. {It indicates which CSS sector the qubit’s incident components belong to, allowing the shared network to apply sector-appropriate behavior without introducing per-qubit parameters.}

The learned posterior generalizes the vanilla update by combining an iteration-dependent reweighting of the component evidence with a state-dependent residual correction:
\begin{equation}
    \Lambda_v^t
    =
    \lambda_v
    +
    w_t
    \left(
        \Delta_{c\to v}^t
        +
        \Delta_{c'\to v}^t
    \right)
    +
    r_{\theta_r}(\boldsymbol h_v^t).
    \label{eq:learned-posterior}
\end{equation}
If decoding has not terminated, the outgoing messages are
\begin{align}
    \Gamma_{v\to c}^t &= \Lambda_v^t - u_t\Delta_{c\to v}^t,
    \\
    \Gamma_{v\to c'}^t &= \Lambda_v^t - u_t\Delta_{c'\to v}^t.
    \label{eq:learned-edge}
\end{align}
Thus each outgoing message is formed by removing the contribution of the component to which it is being sent, preserving the extrinsic structure of the vanilla update while allowing the learned scalar \(u_t\) to adjust the strength of this subtraction.

\Cref{alg:learned-gc} summarizes the full iteration. The component step is unchanged from generalized-check decoding, and the trainable modules enter only after the component outputs have been computed.

\begin{algorithm}[t]
\caption{\textsc{Learned-GC-Decode} for one CSS sector}
\label{alg:learned-gc}
\begin{algorithmic}[1]
\Require syndrome \(\boldsymbol s\), channel LLRs \(\{\lambda_v\}\),
         iteration budget \(T\), fixed SISO component decoder
\State Compute local syndromes \(\boldsymbol s_c\gets\boldsymbol s[R_c]\)
       for all \(c\)
\State Initialize
       \(\boldsymbol h_v^0\gets\boldsymbol 0\) and
       \(\Gamma_{v\to c}^{0}\gets\lambda_v\) for every edge \((v,c)\)
\For{\(t=1,\ldots,T\)}
    \State In parallel over \(c\), compute
    \[
        \boldsymbol\Delta_c^t
        \gets
        \mathrm{SISO}
        (\mathsf H_c,\boldsymbol s_c,\boldsymbol\Gamma_c^{t-1})
    \]
    \State In parallel over \(v\), compute
          \(\boldsymbol m_v^t\), \(\boldsymbol h_v^t\), and
          \(\Lambda_v^t\) using
          \Cref{eq:learned-combiner,eq:learned-gru,eq:learned-posterior}
    \State Set \(\hat e_v^t\gets\mathbf 1[\Lambda_v^t<0]\)
    \If{\(H\hat{\boldsymbol e}^{\,t}=\boldsymbol s\)}
        \State \Return \(\hat{\boldsymbol e}^{\,t}\)
    \EndIf
    \State Update \(\Gamma_{v\to c}^t\) and \(\Gamma_{v\to c'}^t\) using
          \Cref{eq:learned-edge}
\EndFor
\State \Return final hard decision \(\hat{\boldsymbol e}^{\,T}\)
\end{algorithmic}
\end{algorithm}

\subsection{Baseline-equivalent initialization}
\label{sec:learned:init}
The learned architecture is initialized to reproduce the vanilla generalized-check decoder. 

\begin{proposition}[Baseline equivalence]
\label{prop:baseline-equivalence}
Suppose that the learned and vanilla decoders use the same channel LLRs, syndrome, component SISO maps, iteration schedule, and stopping rule.  Under the initialization
\[
    w_t=u_t=1,
    \qquad
    r_{\theta_r}(\cdot)=0,
\]
the learned decoder produces exactly the same posterior LLRs, outgoing edge messages, hard decisions, and stopping behavior as the vanilla generalized-check decoder at every global iteration.
\end{proposition}

\begin{proof}
We proceed by induction on the global iteration \(t\).

At initialization, both decoders use the same channel messages,
\[
    \Gamma_{v\to c}^{0}=\lambda_v
\]
for every edge \((v,c)\).

Assume that the incoming edge messages of the two decoders agree at the beginning of iteration \(t\).  Because the local SISO maps and local syndromes are identical, they return the same component extrinsic messages
\[
    \Delta_{c\to v}^t
\]
for every incident pair \((c,v)\).

Under \Cref{eq:learned-posterior}, the learned posterior update becomes
\[
    \Lambda_v^t
    =
    \lambda_v
    +
    \Delta_{c\to v}^t
    +
    \Delta_{c'\to v}^t,
\]
which is exactly the vanilla posterior update in \Cref{eq:v-app}.  Hence both decoders produce the same hard decision at iteration \(t\) and therefore make the same stopping decision.

If decoding continues, the learned outgoing message satisfies
\[
    \Gamma_{v\to c}^t
    =
    \Lambda_v^t-\Delta_{c\to v}^t,
\]
and similarly for \(c'\).  These are precisely the vanilla extrinsic updates in \Cref{eq:v-ext}.  Thus the outgoing edge messages agree, establishing the induction hypothesis for iteration \(t+1\).

Therefore all posterior LLRs, edge messages, hard decisions, and stopping decisions coincide at every iteration.
\end{proof}

\subsection{End-to-end training across decoder iterations}
\label{sec:learned:training}
During training, we run the decoder for $T_{\rm tr}$ iterations and compute gradients of the training loss through all of the intermediate message and hidden-state updates. This allows the learned parameters to be optimized according to how their updates affect decoding performance over multiple iterations. Because the same learned modules are reused at each iteration, this corresponds to backpropagation through time across the $T_{\rm tr}$ decoding iterations. With exact BCJR components, the local SISO map is differentiable with respect to its incoming LLRs, allowing gradients to pass through the fixed component stage into the learned global parameters.

At iteration $t$, the predicted marginal error probability is 
\begin{equation}
    \hat p_v^t=\sigma(-\Lambda_v^t)
    \label{eq:soft-error-prob}
\end{equation}
where $\sigma(x)=(1+e^{-x})^{-1}$. For a binary error bit $e_v \in \{0,1\}$, the binary cross-entropy (BCE) loss is
\begin{equation}
    \mathrm{BCE}(\hat p_v^t,e_v)=-e_v\log \hat p_v^t
    -(1-e_v)\log(1-\hat p_v^t).
    \label{eq:bce}
\end{equation}
The BCE term encourages the decoder to reproduce the particular physical error that was sampled. However, for a quantum code, this is stronger than the actual decoding objective: two corrections that differ by a stabilizer
act identically on the logical state. A purely bitwise loss therefore does not distinguish a harmless stabilizer-equivalent deviation from one that changes the logical class.

To provide this equivalence-aware signal, we supplement the BCE with a degeneracy term that tests whether the residual between the predicted and sampled errors lies in the same-type stabilizer group, following the degeneracy-aware losses used for learned quantum decoders \cite{liu2019neuralbp,maan2025astra}. Define the soft residual 
\begin{equation}
    \xi_v^t
    =
    \hat p_v^t\oplus_s e_v
    =
    e_v(1-\hat p_v^t)+(1-e_v)\hat p_v^t,
    \label{eq:soft-residual}
\end{equation}
which reduces to the ordinary XOR $\hat e_v^t\oplus e_v$ in the hard-decision limit. Let \(M_{\rm deg}\) be a binary test matrix whose $\mathbb{F}_2$  kernel is the same-type stabilizer subspace for the CSS sector being decoded. Concretely,
it contains the opposite-type stabilizer checks together with a basis of opposite-type logical operators, so that
\[
    M_{\rm deg}\xi=0
\]
holds exactly when a binary zero-syndrome residual $\xi$ is a stabilizer rather than a nontrivial logical operator.  We use the differentiable soft parity relaxation
\begin{equation}
    \mathcal L_{\rm deg}^t
    =
    \sum_j
    \left|
        \sin\!\left[
            \frac{\pi}{2}
            \sum_v (M_{\rm deg})_{jv}\xi_v^t
        \right]
    \right|.
    \label{eq:deg-loss}
\end{equation}

Combining the BCE and degeneracy terms, the total training objective is
\begin{equation}
    \mathcal L(\Theta)
    =
    \mathbb E
    \left[
        \sum_{t=1}^{T_{\rm tr}}
        \gamma^{T_{\rm tr}-t}
        \left(
            \sum_v
            \mathrm{BCE}(\hat p_v^t,e_v)
            +
            \kappa\,\mathcal L_{\rm deg}^t
        \right)
    \right],
    \label{eq:training-loss}
\end{equation}
where $\gamma\in(0,1]$ discounts contributions from earlier iterations and $\kappa\geq0$ controls the relative weight of the degeneracy term. The final decoder is evaluated by the hard logical-failure criterion in \Cref{sec:gcheck:objective}. Implementation hyperparameters and checkpoint-selection details are given with the experimental protocol in \Cref{sec:exp:protocol}.

Note that the loss in \Cref{eq:training-loss} specifies how a sampled error contributes to optimization, but not which errors are sampled. That distinction is important for our second contribution: \Cref{sec:training-dist} changes the
training distribution while keeping the architecture and physical evaluation channel fixed. 

\section{Training beyond the physical noise distribution}\label{sec:training-dist}
The physical noise model determines how the decoder is evaluated, but it need not be the most informative distribution for training. Our approach therefore keeps the physical channel fixed for evaluation while modifying the training distribution to allocate more examples to the remaining failure modes of the decoder. We first identify a limitation of sampling training data through the physical error rate, then introduce fault-weight-aware sampling and failure-guided mining to concentrate training on informative errors. Finally, we mix these targeted examples with physical-error-rate-sampled examples to retain broader coverage of the physical channel.

\subsection{Limitations of physical-error-rate sampling for training} \label{sec:training-dist:limits}
The physical error rate $p$ is the parameter used for evaluation, but it is an indirect parameter for allocating a finite training budget. Under the i.i.d. channel considered here, the physical error distribution $P_p$ can be decomposed according to fault weight,
\begin{equation}
    P_p(e)=\sum_{f=0}^n \pi_p(f)\,P(e\mid F=f),
    \qquad
    \pi_p(f)=\binom nf p^f(1-p)^{n-f}.
    \label{eq:channel-weight-decomp}
\end{equation}

In physical-error-rate sampling, we first sample $p\sim\mu_{\rm train}$, where $\mu_{\rm train}$ is the distribution of physical error rates used for training, and then draw $e\sim P_p$. We denote the resulting training distribution by
\begin{equation}
    D_{\rm phys}(e)
    =
    \mathbb E_{p\sim\mu_{\rm train}}
    \bigl[P_p(e)\bigr].
    \label{eq:dphys}
\end{equation}
The resulting fraction of training examples at weight $f$ is
\begin{equation}
    P_{D_{\rm phys}}(F=f)=\bar{\pi}(f)
    =
    \mathbb{E}_{p\sim\mu_{\rm train}}
    \bigl[\pi_p(f)\bigr].
    \label{eq:training-weight-marginal}
\end{equation}
Thus, physical-error-rate sampling controls the allocation of training examples across fault weights only indirectly.

This distinction becomes important once a strong vanilla decoder is already available. Recall from \Cref{eq:qf-decomp}, 
\begin{equation}
    \mathrm{LER}_{\theta}(p)=\sum_f \pi_p(f) q_f(p;\theta).
\end{equation}
At low $p$, the smallest fault weights for which $q_f$ remains nonzero provide the leading contributions to the LER. Samples with smaller weights are already solved and provide little information for improving the decoder, while samples with far larger weights do not address the failure modes controlling the low-$p$ curve. A finite physical-error-rate-sampled training set can therefore spend most of its budget away from the first unresolved strata. 

\begin{figure}[h]
    \centering
    \includegraphics[width=0.75\linewidth]{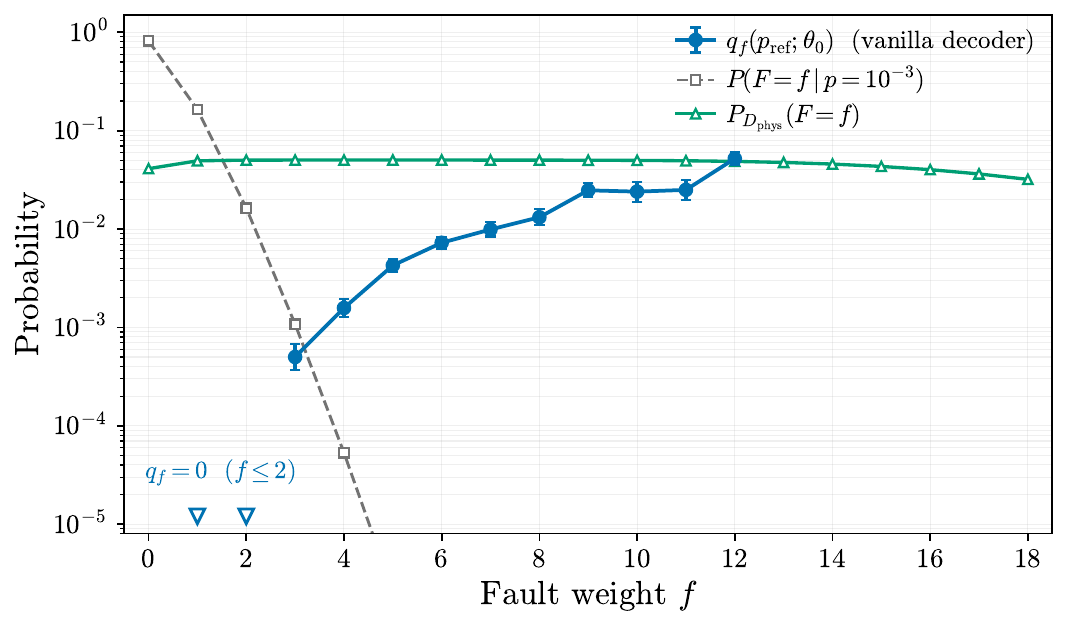}
    \caption{Mismatch between channel sampling and the vanilla decoder's fault-weight failure profile for the $[[200,10,10]]$ code. Blue shows the conditional failure probability $q_f(p_{\rm ref};\theta_0)$ at the fixed reference prior $p_{\rm ref}=10^{-2.5}$; the $f\le2$ strata were exhaustively enumerated with zero failures (downward triangles shown at the plotting floor). Gray shows the physical-channel fault-weight distribution at
    $p=10^{-3}$, which is concentrated primarily on weights already corrected by the vanilla decoder. Green shows the fault-weight marginal defined in \Cref{eq:training-weight-marginal} induced by the physical-error-rate sampling \(D_{\mathrm{phys}}\), obtained by sampling \(p\sim U(0.001,0.1)\). Physical-error-rate training therefore spreads its finite sample budget over a broad range of fault weights rather than concentrating on the low-weight strata where the decoder first begins to fail.}
    \label{fig:frontier}
\end{figure}

\Cref{fig:frontier} illustrates this mismatch for the $[[200,10,10]]$ code. The low-$p$ physical channel is concentrated primarily on weights already corrected by the vanilla decoder, whereas the channel-matched training
distribution spreads its mass over a much broader range of fault weights. Neither distribution therefore selectively emphasizes the low-weight strata where the vanilla decoder first begins to fail.

This is a general finite-sample difficulty in data-driven decoding. Peters formalizes a closely related notion of \emph{example importance}: to improve over a baseline decoder, the learner must observe examples on which the baseline fails, yet such examples can become exponentially rare when the baseline already corrects all errors up to some weight \cite{peters2025importance}. Ninkovi\'c et al.\ address a simpler instance of the same sampling problem by constructing their training set semi-controllably in error weight rather than drawing every example directly from a fixed-error-rate channel \cite{ninkovic2024gnn}. Related work on active deep decoding similarly argues for sampling errors near the decoder's decision boundary rather than errors that are either already trivial or of excessively high weight \cite{noghrei2025active}.

These observations motivate two levels of training-data control. We first sample fault weight directly, so that the finite training budget can be concentrated on the first unresolved strata, as described in \Cref{sec:training-dist:weight}. However, fault weight alone does not identify the difficult patterns within a stratum. We therefore supplement the weight-aware sampling with failure-guided mining (\Cref{sec:training-dist:mine}), which preferentially revisits errors that the current decoder fails to correct.

\subsection{Fault-weight-aware sampling}
\label{sec:training-dist:weight}
The limitation identified in \Cref{sec:training-dist:limits} suggests controlling the fault weight directly rather than obtaining it indirectly through a sampled physical error rate. We therefore define a fault-weight-aware distribution $D_{\rm weight}$ by first sampling a fault weight 
\[F \sim \nu,\]
where {$\nu$} is a prescribed distribution over fault weights, and then sampling an error 
\[e \sim P(e \mid F).\]
Therefore,
\begin{equation}
    D_{\rm weight}(e)
    =
    \sum_{f=0}^{n}
    \nu(f)\,P(e\mid F=f).
    \label{eq:dweight}
\end{equation}
This only changes the sampling distribution over fault weights from $\bar{\pi}(f)$ to $\nu(f)$, while the conditional distribution of error patterns within each fault-weight stratum is unchanged.

The target distribution $\nu$ is chosen to emphasize the low-weight strata at which the vanilla decoder first exhibits nonzero failures, while retaining a smaller amount of higher-weight training data. In our implementation, we use a truncated channel-shaped profile, 
\begin{equation}
    \nu(f)
    \propto
    \binom{n}{f}(p^\star)^f(1-p^\star)^{n-f}
    \mathbf{1}\{f_{\min}\le f\le f_{\max}\},
    \label{eq:dweight-profile}
\end{equation}
with normalization over the selected support. Here $p^\star$ is a parameter that determines the relative frequencies of the sampled fault weights, and it is not the physical error rate at which the decoder is evaluated. The values of $f_{\min}$, $f_{\max}$, and $p^\star$ used in the experiments are specified in \Cref{sec:experiments}.

This construction separates two roles that are coupled under physical-error-rate sampling. The physical channel remains the distribution for decoder performance evaluation, while $D_{\rm weight}$ determines how a finite training budget is allocated across fault-weight strata. In particular, the training distribution need not itself correspond to any single physical error rate.

\subsection{Failure-guided mining}
\label{sec:training-dist:mine}
Fault-weight-aware sampling controls which fault-weight strata receive the training budget, but it does not distinguish easy and difficult patterns within a fixed stratum. If $N_f$ weight-$f$ examples are sampled and the reference decoder has conditional failure probability $q_f(p;\theta_{\rm ref})$, then only approximately
\[
N_f q_f(p;\theta_{\rm ref})
\]
of these examples are expected to expose a decoder failure. Once $q_f$ becomes small, a substantial fraction of the samples drawn from an otherwise relevant fault-weight stratum may already be decoded correctly and provide little information about the remaining failure modes. 

To concentrate training signal further, we construct a failure-guided distribution by retaining errors on which a reference decoder fails. Let
\begin{equation}
    \mathcal F_{\theta_{\rm ref}}(e)
    =
    \mathbf{1}
    \!\left\{
        \text{decoder with }\theta_{\rm ref}
        \text{ fails on }e
    \right\}.
\end{equation}
denote the corresponding failure indicator. Starting from the fault-weight-aware distribution $D_{\rm weight}$, the ideal mined distribution is 
\begin{equation}
    D_{\rm mine}(e)
    =
    \frac{
        D_{\rm weight}(e)\,
        \mathcal F_{\theta_{\rm ref}}(e)
    }{
        \Pr_{e'\sim D_{\rm weight}}
        \!\left[
            \mathcal F_{\theta_{\rm ref}}(e')=1
        \right]
    }.
    \label{eq:dmine}
\end{equation}
Operationally, candidate errors are drawn from $D_{\rm weight}$, decoded using $\theta_{\rm ref}$, and failures are collected for subsequent training. The precise mining procedure and construction of the candidate pool used in our experiments are specified in \Cref{sec:experiments}. This strategy is related to boosted and active decoding methods that train subsequent models on examples not corrected by an existing decoder \cite{kwak2023boosting,gicev2023scalable}.

\subsection{Mixed training distributions}
\label{sec:training-dist:mix}
The increased selectivity of $D_{\rm mine}$ introduced above also moves the training distribution farther from the physical channel. Therefore, training only on mined failures can overemphasize a restricted set of failure modes at the expense of broader performance. We address this specialization--coverage tradeoff by combining $D_{\rm phys}$, $D_{\rm weight}$, and $D_{\rm mine}$. $D_{\rm phys}$ preserves broad coverage of the physical channel, $D_{\rm weight}$ reallocates samples toward selected fault-weight strata, and $D_{\rm mine}$ further concentrates on patterns that expose failures of the reference decoder.

We first combine fault-weight-aware and mined examples into a targeted distribution,
\begin{equation}
    D_{\rm target}
    =
    (1-\beta)D_{\rm weight}
    +
    \beta D_{\rm mine},
    \qquad
    0\le \beta\le 1.
    \label{eq:dtarget}
\end{equation}
We then mix this targeted distribution with the channel-matched distribution,
\begin{equation}
    D_{\alpha}
    =
    (1-\alpha)D_{\rm phys}
    +
    \alpha D_{\rm target},
    \qquad
    0\le \alpha\le 1.
    \label{eq:dalpha}
\end{equation}
Thus, $\alpha=0$ recovers the original physical-error-rate-based training distribution, whereas $\alpha=1$ corresponds to the targeted-only training distribution. The mixture parameters $\alpha$ and $\beta$ used in our experiments are specified in \Cref{sec:experiments}.

\section{Experiments}\label{sec:experiments}
We evaluate the proposed decoder across several quantum Tanner code instances, primarily under an i.i.d.\ depolarizing noise model, and additionally under
biased Pauli noise to test robustness beyond the main depolarizing setting. This section specifies the code and decoder configurations used in the experiments, the training and model-selection protocol, and the evaluation procedure, including the rare-event estimation used in the low-error-rate regime.

\subsection{Codes and noise model}
\label{sec:exp:noise}
\paragraph{Code instances.}
We evaluate the decoder on the QT instances listed in \Cref{tab:instances}. The $[[144,12,11]]$, $[[200,10,10]]$, and $[[250,10,15]]$ codes form the principal evaluation set. $[[72,14,4]]$ is additionally used as a source code in the cross-code transfer experiments. For each CSS sector, the parity checks are grouped into the generalized checks described in \Cref{sec:gcheck:qt}. The resulting component codes are small enough that their exact SISO maps can be evaluated by BCJR.

\begin{table}[h]
    \centering
    \begin{tabular}{|l|c|c|c|c|}
        \hline
        \textbf{Code instance}
        & \textbf{$[[n,k,d]]$}
        & \textbf{Components per sector}
        & \textbf{Local $(n_c,m_c)$}
        & \textbf{BCJR states} \\
        \hline

        QT-72  \cite{radebold2025explicit}
        & $[[72,14,4]]$
        & $8$
        & $(18,4)$
        & $16$ \\
        \hline

        QT-144 \cite{leverrier2025small}
        & $[[144,12,11]]$
        & $8$
        & $(36,9)$
        & $512$ \\
        \hline

        QT-200 \cite{radebold2025explicit}
        & $[[200,10,10]]$
        & $16$
        & $(25,6)$
        & $64$ \\
        \hline

        QT-250 \cite{radebold2025explicit}
        & $[[250,10,15]]$
        & $20$
        & $(25,6)$
        & $64$ \\
        \hline
    \end{tabular}
    \caption{
        QT code instances used in the experiments and their
        generalized-check structure.
    }
    \label{tab:instances}
\end{table}

\paragraph{Depolarizing noise.}
We use the code-capacity i.i.d.\ depolarizing channel with physical error rate $p$. The Pauli error probability on each qubit is
\begin{equation}
    P(I)=1-p, 
    \qquad
    P(X)=P(Y)=P(Z)=\frac{p}{3},
    \label{eq:depolarizing-channel}
\end{equation}
Let $F$ be the number of qubits affected by a nontrivial Pauli error. Then 
\begin{equation}
    F\sim\operatorname{Binomial}(n,p).
    \label{eq:fault-count}
\end{equation}
The $X$- and $Z$-error sectors are decoded separately. Under depolarizing noise, the two sectors have the same marginal error probability 
\begin{equation}
    q_X(p)=q_Z(p)=q(p)=\frac{2p}{3}.
    \label{eq:sector-error-rate}
\end{equation}
Accordingly, both sectors use the same channel prior
\begin{equation}
    \lambda(p)
    =
    \log\frac{1-q(p)}{q(p)}
    =
    \log\frac{1-2p/3}{2p/3}.
    \label{eq:experimental-channel-llr}
\end{equation}

\paragraph{Biased Pauli noise.}
To test robustness beyond the depolarizing noise channel, we additionally consider a $Z$-biased Pauli channel with $P(X)=P(Y)$ and $P(Z)=\eta P(X)$ where $\eta \ge 1$, giving
\begin{equation}
    P(I)=1-p,
    \qquad
    P(X)=P(Y)=\frac{p}{\eta+2},
    \quad
    P(Z)=\frac{\eta p}{\eta+2},
    \label{eq:biased-pauli-channel}
\end{equation}
Thus, $\eta=1$ recovers the depolarizing channel, while larger $\eta$ corresponds to a stronger $Z$ bias. The marginal error rates in the two CSS sectors are
\[
    q_X=P(X)+P(Y),
    \qquad
    q_Z=P(Z)+P(Y),
\]
with corresponding priors
\[
    \lambda_X=\log\frac{1-q_X}{q_X},
    \qquad
    \lambda_Z=\log\frac{1-q_Z}{q_Z}.
\]
Both the learned and vanilla decoders use priors matched to the biased evaluation channel.

\subsection{Experimental design, training, and model selection}
\label{sec:exp:protocol}
We organize the experiments around the following five questions:
\begin{enumerate}
    \item \textbf{Learned global update.}
    Does learning the global message passing rule improve the
    vanilla generalized-check decoder when the exact BCJR component decoder is held fixed?
    
    \item \textbf{Training distribution.}
    Does reallocating the finite training budget by fault-weight-aware sampling and failure-guided mining improve the learned global message passing?

    \item \textbf{Cross-code transfer.}
    Does the learned global message passing transfer to different QT instances without target-code retraining?

    \item \textbf{Robustness to biased Pauli noise.}
    Does the mixed-trained decoder retain its improvement under biased Pauli noise without retraining?

    \item \textbf{Decoder benchmark.}
    How does the final learned decoder compare with other decoding baselines?
\end{enumerate}
\Cref{tab:experimental-design} summarizes the corresponding comparisons and the principal quantities held fixed in each experiment.
\begin{table}[h]
    \centering
    \small
    \renewcommand{\arraystretch}{1.15}
    \begin{tabular}{
        |p{0.18\linewidth}|
        p{0.34\linewidth}|
        p{0.38\linewidth}|}
        \hline
        \textbf{Experiment}
        & \textbf{Comparison elements}
        & \textbf{Main components}
        \\
        \hline

        Learned global update
        &
        BCJR+vanilla and BCJR+learned trained with $D_{\rm phys}$ (\Cref{eq:dphys})
        &
        Same BCJR component decoder and decoding setup; only the global message passing differs.
        \\
        \hline

        Training distribution
        &
        $D_{\rm phys}$ (\Cref{eq:dphys}), $D_{\rm weight}$ (\Cref{eq:dweight}), and
        $D_{\alpha}$ (\Cref{eq:dalpha}) for
        $\alpha\in\{0,0.25,0.5,1\}$
        &
        Same learned model and training protocol; only the training distribution differs.
        \\
        \hline

        Cross-code transfer
        &
        Different QT instances used for training and evaluation
        &
        No target-code optimization; learned parameters are unchanged and reused.
        \\
        \hline

        Robustness to biased noise
        &
        Mixed-trained decoder evaluated under the $Z$-biased Pauli channel of
        \Cref{eq:biased-pauli-channel}
        &
        Same learned model; no retraining under biased noise; bias-channel-matched priors are used.
        \\
        \hline

        Decoder benchmark
        &
        BP+OSD, BP+SSF, SOGRAND+vanilla,
        BCJR+vanilla, and BCJR+learned
        &
        All decoders use the same evaluation errors and logical-failure criterion.
        \\
        \hline
    \end{tabular}
    \caption{Summary of the experimental comparisons and principal controls.}
    \label{tab:experimental-design}
\end{table}

\paragraph{Training protocol and model selection.}
All learned decoders use the architecture described in \Cref{sec:learned} with hidden-state dimension $d_h=32$ and are evaluated for up to $T=20$ iterations. Training unrolls $T_{\rm tr}=5$ iterations using $\gamma=0.9$ and $\kappa=0.5$ in \Cref{eq:training-loss}. We optimize with Adam at learning rate $10^{-3}$, using batches of 96 errors and at most 30 epochs.

Every two epochs, the current model is compared with a fixed reference decoder on the same held-out errors. We select the checkpoint with the largest net gain, defined as the number of errors corrected by the learned model but not the reference minus the number corrected by the reference but not the learned model. Training stops after five validation checks without improvement, and the reference decoder is retained if no checkpoint achieves a positive net gain. For $D_{\rm phys}$ training, the reference is the vanilla decoder. For targeted and mixed training, it is the transferred checkpoint used to initialize training. All validation, mining, and evaluation samples are generated independently.

\subsubsection{Experiment I: effect of the learned global update.}
The first experiment isolates the effect of learning the global message passing rule by keeping the component decoder and training distribution fixed. We compare BCJR+vanilla and BCJR+learned on each of the three principal QT instances. Both decoders use the same generalized-check decomposition, exact BCJR component SISO maps, channel prior, iteration schedule, and stopping rule. The learned model differs only in the learned global message passing stage described in \Cref{sec:learned} and is trained using the ordinary physical-error-rate-sampled distribution $D_{\rm phys}$. To isolate the effect of the learned global update itself, we exclude the targeted fault-weight sampling and failure mining from the training. BP+OSD is also included in the corresponding results as an external reference.

\subsubsection{Experiment II: effect of training distribution.}
The second experiment isolates the effect of training distribution by keeping the learned architecture fixed. We perform this controlled study on the $[[200,10,10]]$ instance. 

We first isolate the effect of fault-weight-aware sampling by comparing $D_{\rm phys}$ with $D_{\rm weight}$. The channel-matched distribution $D_{\rm phys}$ is generated by sampling $p$ uniformly from the interval $[10^{-3}, 10^{-1}]$ and then an error from the channel,
\[
p\sim U(10^{-3},10^{-1}),\qquad e\sim P_p,
\]
with the decoder prior $\lambda(p)$. For $D_{\rm weight}$, we use the fault-weight-aware distribution in \Cref{sec:training-dist:weight} with
\[
p^\star = 10^{-2},\qquad f_{\min}=3, \qquad f_{\max}=12.
\]
This comparison tests whether allocating more training examples directly to the low fault weights where the decoder begins to fail improves performance.

We next isolate the additional effect of failure-guided mining. Starting from the same $D_{\rm weight}$ distribution, we construct
\[
D_{\rm target}
    =
    \frac{1}{2}D_{\rm weight}
    +
    \frac{1}{2}D_{\rm mine}.
\]
Comparing $D_{\rm weight}$ with $D_{\rm target}$ therefore measures the effect of adding examples that are specifically misdecoded by the reference decoder.

Finally, we study the tradeoff between the targeted training and broader coverage of the physical channel by mixing $D_{\rm target}$ with $D_{\rm phys}$ as in \Cref{eq:dalpha},
\[
D_{\alpha}
    =
    (1-\alpha)D_{\rm phys}
    +
    \alpha D_{\rm target},
    \qquad
    \alpha\in\{0,0.25,0.5,1\}.
    \label{eq:exp-dalpha}
\]
Here $\alpha=0$ is the channel-matched control and $\alpha=1$ uses only the targeted distribution. Intermediate values test whether retaining some channel-matched samples can preserve performance at higher physical error rates while maintaining the low-weight gains of targeted training. Training for all mixtures starts from the same transferred $[[72,14,4]]$ learned checkpoint and use the same architecture, loss, and training budget.

\subsubsection{Experiment III: cross-code transfer.}
The third experiment tests whether the learned global message-passing rule transfers across QT instances without retraining on the target code. A checkpoint trained on a source code is applied directly to a different target code, using the same learned global modules together with the target code's exact BCJR component decoders.

To isolate transfer of the learned global update from effects of the training distribution, we first consider checkpoints trained with the channel-matched distribution $D_{\rm phys}$. We evaluate transfer across QT instances with different numbers of physical qubits as follows:
\[
    72\!\to\!144,
    \qquad
    200\!\to\!144,
    \qquad
    72\!\to\!250,
    \qquad
    200\!\to\!250,
\]
and compare each transferred model with a $D_{\rm phys}$-trained model trained natively on the corresponding target code. The $200!\to!144$ experiment probes transfer from a larger to a smaller code, while the two transfers to $[[250,10,15]]$ compare source codes with different sizes and distances.

In addition, we test whether the improvements obtained from targeted training also transfer. The mixed-training model learned on $[[200,10,10]]$ is applied unchanged to $[[250,10,15]]$ and compared with a model trained natively on $[[250,10,15]]$ using the same mixed-training strategy. 

\subsubsection{Experiment IV: robustness to biased Pauli noise.}
The fourth experiment evaluates the frozen mixed-trained decoder under non-depolarizing physical noise, establishing that the learned update is not specialized to its training channel. We perform this study on the $[[200,10,10]]$ instance using the $Z$-biased Pauli channel of \Cref{eq:biased-pauli-channel} with $\eta \in\{1,3,10,30,100\}$, where $\eta=1$ recovers the depolarizing channel and larger $\eta$ corresponds to stronger $Z$ bias.

We compare BCJR+learned with BCJR+vanilla on the same biased-error samples, and both decoders receive the channel priors $\lambda_X$ and $\lambda_Z$ matched to the corresponding values of $\eta$. The learned model is unchanged throughout the experiment and no retraining is performed using biased-noise samples.

\subsubsection{Experiment V: final decoder benchmark.}
The final experiment compares the learned decoder with other decoder families. On each of the three principal QT instances, we evaluate the following five decoders:
\[
\mathrm{BP+OSD},\qquad
    \mathrm{BP+SSF},\qquad
    \mathrm{SOGRAND+vanilla},\qquad
    \mathrm{BCJR+vanilla},\qquad
    \mathrm{BCJR+learned}.
\]
All decoders are evaluated on a common set of physical error samples using the same logical failure criterion. The evaluation and rare-event estimation procedures used for these comparisons are described in \Cref{sec:exp:metrics}.

\subsection{Evaluation metrics and rare-event estimation}\label{sec:exp:metrics}
We evaluate all decoders using the logical-error criterion and fault-weight-resolved quantities defined in \Cref{sec:gcheck:objective}. All decoders being compared are evaluated on the same physical error samples so that differences in their performance are not caused by differences in evaluation data.

At intermediate and high physical error rates, we estimate the LER directly by Monte Carlo sampling from the error channel. However, at low physical error rates, logical failures are rare, so direct Monte Carlo becomes inefficient. We therefore use a fault-weight-stratified evaluation. For each fault weight $f\leq F_{\rm eval}$, errors are sampled conditional on $F=f$ and used to estimate $\widehat q_f$. 

For the fault-weight-stratified evaluation, we use a fixed reference error rate $p_{\rm ref}=10^{-2.5}$ to estimate $\widehat q_f(p_{\rm ref};\theta)$. The low-$p$ LER is then estimated by reweighting with physical-channel fault-weight probabilities, 
\begin{equation}
    \widehat{\mathrm{LER}}_{\rm strat}(p)
    =
    \sum_{f=0}^{F_{\rm eval}}
    \binom{n}{f}p^f(1-p)^{n-f}
    \widehat q_f(p_{\rm ref};\theta).
    \label{eq:ler-stratified-estimator}
\end{equation}

Because this reconstructed LER includes only fault weights up to $F_{\rm eval}$, the omitted physical-channel probability mass is 
\begin{equation}
    \tau(p)
    =
    \Pr(F>F_{\rm eval}\mid p)
    =
    \sum_{f=F_{\rm eval}+1}^{n}
    \binom{n}{f}p^f(1-p)^{n-f}.
    \label{eq:tail-probability}
\end{equation}
We use the stratified reconstruction only when $\tau(p)\leq 0.01$. Outside this range, performance evaluated using direct Monte Carlo estimates. 

Although the physical fault weight $f$ is fixed, the learned decoder also receives the channel LLR $\lambda(p)$ as an input. Its conditional failure probability $q_f(p;\theta)$ can therefore depend on the assumed physical error rate $p$. Our fault-weight-stratified evaluation uses a single $p_{\rm ref}$, so replacing $q_f(p;\theta)$ by $q_f(p_{\rm ref};\theta)$ in \Cref{eq:ler-stratified-estimator} is an approximation rather than an exact identity. We validate the resulting low-$p$ estimates against direct Monte Carlo in the region where both methods are practical and use direct Monte Carlo whenever the two are not consistent.

When no failures are observed among evaluation errors of a given fault weight, we report a upper bound rather than treating the empirical failure probability as exactly zero. 

\section{Results and Discussion}\label{sec:results}
We present the results of the five experiments introduced in \Cref{sec:experiments}. 
\subsection{Experiment I: Learned global update}
\begin{figure}[!htbp]
    \centering
    \includegraphics[width=\textwidth]{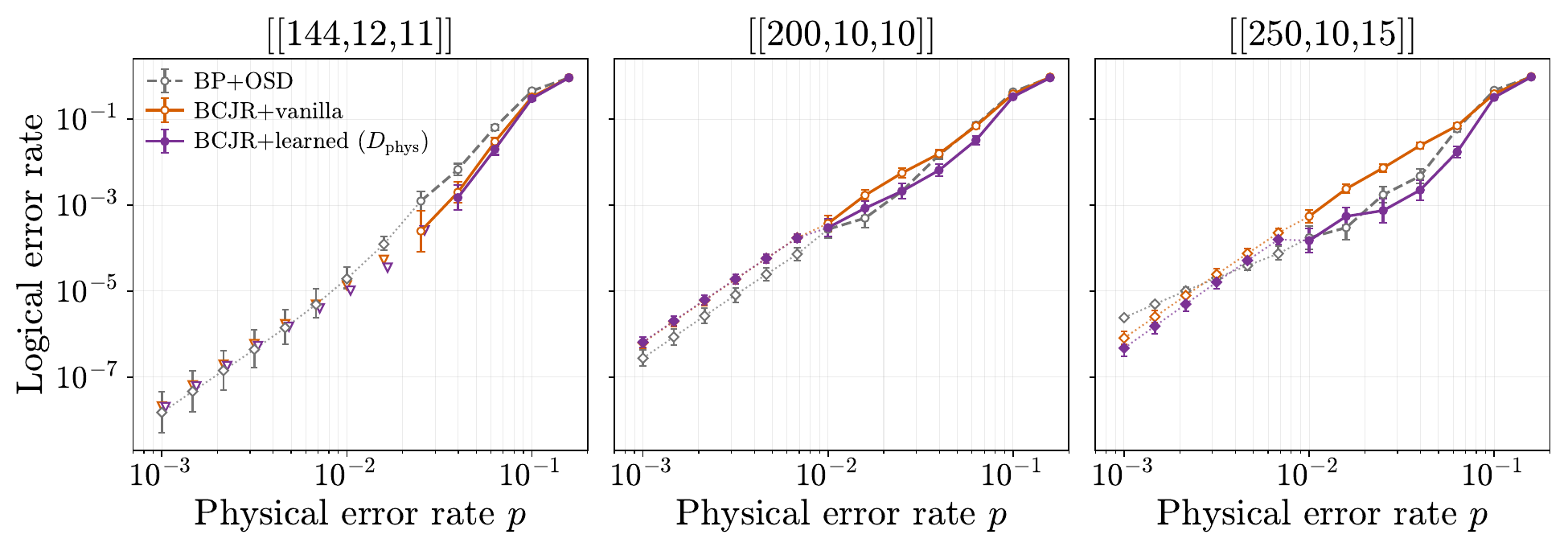}
    \includegraphics[width=\textwidth]{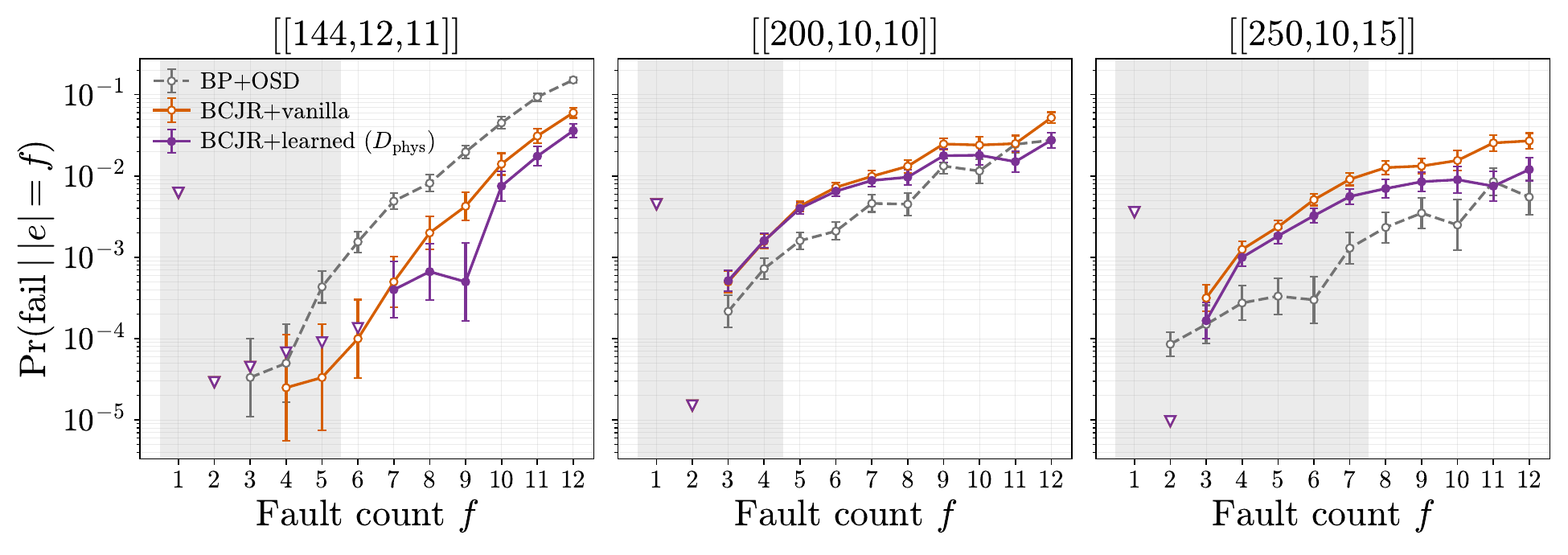}
    \caption{Experiment I: comparison of BCJR+learned trained with $D_{\rm phys}$,
    BCJR+vanilla, and BP+OSD on $[[144,12,11]]$, $[[200,10,10]]$, and $[[250,10,15]]$. Top: logical error rate versus physical error rate $p$. Circles show direct Monte Carlo estimates and diamonds show the low-$p$ reconstruction described in \Cref{sec:exp:metrics}.
    Bottom: conditional failure probability
    $\widehat q_f(p_{\rm ref};\cdot)$ at $p_{\rm ref}=10^{-2.5}$ as a function of fault weight $f$.
    Shading marks $f\leq\lfloor(d-1)/2\rfloor$, and downward triangles indicate upper bounds for fault weights with no observed failures.}
    \label{fig:expI}
\end{figure}

\Cref{fig:expI} compares BCJR+learned trained with $D_{\rm phys}$, with BCJR+vanilla on the three principal QT instances. BP+OSD is included as an external reference. The effect of learning is strongly code-dependent. For $[[144,12,11]]$, the learned and vanilla decoders remain close across the evaluated physical error rates, indicating little room for improvement over the already strong vanilla decoder. A clearer improvement appears for $[[200,10,10]]$, particularly at intermediate and higher $p$. The largest improvement is observed for $[[250,10,15]]$, where the learned decoder consistently lowers the LER over a broad range of $p$.

The fault-weight-resolved results in the bottom row of \Cref{fig:expI} illustrate where these gains arise. For $[[200,10,10]]$, the learned and vanilla decoders perform similarly at the lowest fault weights where failures first appear, while the learned decoder improves more clearly from approximately $f=6$ onward. For $[[250,10,15]]$, learning improves a broader range of fault weights. These results show that learning the global message passing can improve the generalized-check decoder when the vanilla global stage leaves room for improvement. 

\subsection{Experiment II: Training-distribution}
We next examine how the training distribution affects the learned decoder on the $[[200,10,10]]$ instance. 

\begin{figure}[!htbp]
    \centering
    \begin{subfigure}[t]{0.48\textwidth}
        \centering
        \includegraphics[width=\linewidth]{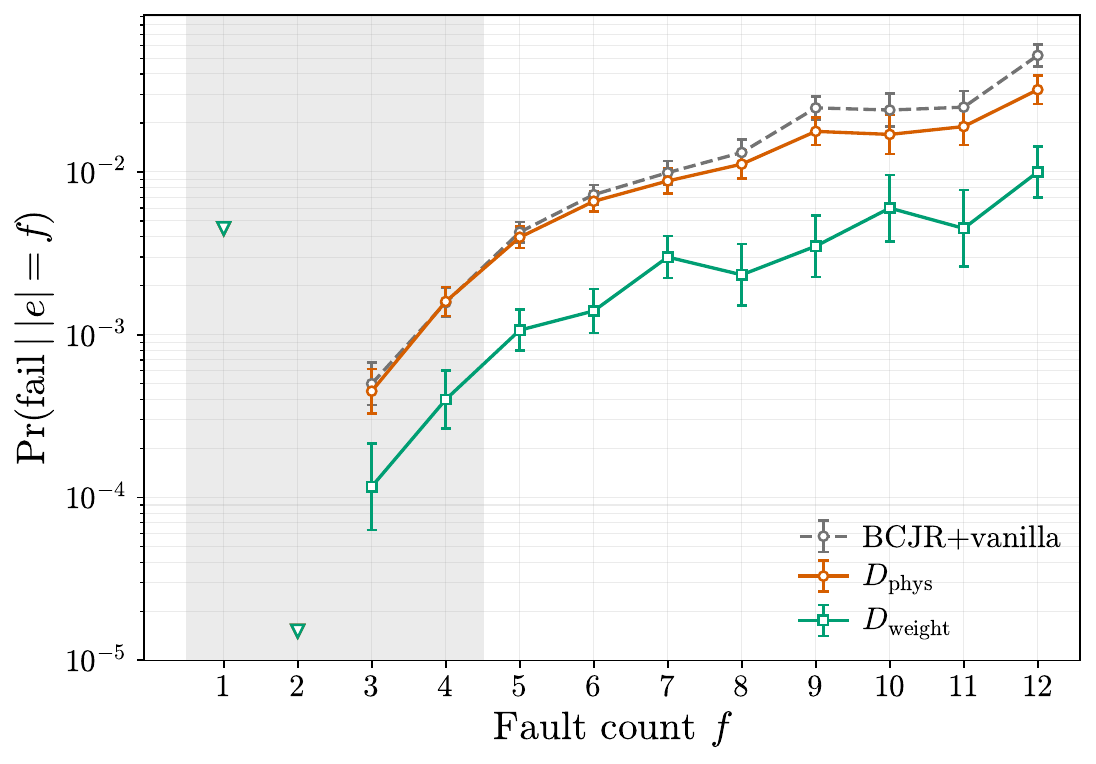}
        \caption{
        Fault-weight-aware sampling:
        $D_{\rm phys}$ compared with $D_{\rm weight}$.
        }
        \label{fig:expII-stageA}
    \end{subfigure}
    \hfill
    \begin{subfigure}[t]{0.48\textwidth}
        \centering
        \includegraphics[width=\linewidth]{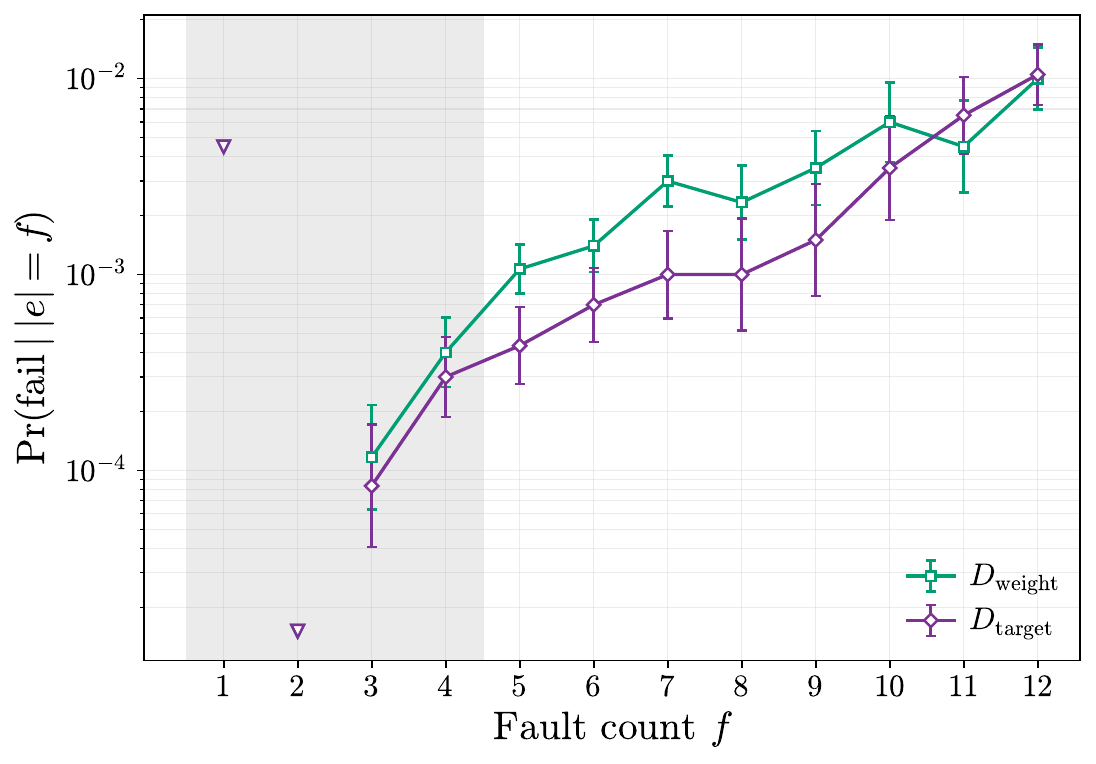}
        \caption{
        Failure-guided mining:
        $D_{\rm weight}$ compared with $D_{\rm target}$.
        }
        \label{fig:expII-stageB}
    \end{subfigure}
    \caption{Effects of fault-weight-aware sampling and failure-guided mining on the learned decoder's performance on $[[200,10,10]]$.}
    \label{fig:expII-stagesAB}
\end{figure}

\paragraph{Fault-weight-aware sampling.}
We first compare training with $D_{\rm phys}$ and $D_{\rm weight}$. As shown in \Cref{fig:expII-stageA}, directly controlling the fault-weight distribution produces a clear reduction in the conditional failure probability beginning at the first fault weights where the decoder fails. The improvement also extends to larger fault weights. In contrast, training with $D_{\rm phys}$ remains close to the vanilla decoder over much of the low-weight range. This confirms that reallocating the training data across fault weights can substantially improve the performance on the errors that remain difficult for the decoder.

\paragraph{Failure-guided mining.}
We next compare $D_{\rm weight}$ with $D_{\rm target}$ to determine the additional effect of failure-guided mining. As shown in \Cref{fig:expII-stageB}, adding mined failures further lowers the failure probability across much of the low- and intermediate-weight range. The additional improvement is smaller than the change from $D_{\rm phys}$ to $D_{\rm weight}$ and is not uniform across all fault weights, but it shows that emphasizing errors actually misdecoded by the reference decoder provides a further benefit beyond fault weight alone.

\begin{figure}[!htbp]
    \centering
    \begin{subfigure}[t]{0.48\textwidth}
        \centering
        \includegraphics[width=\linewidth]{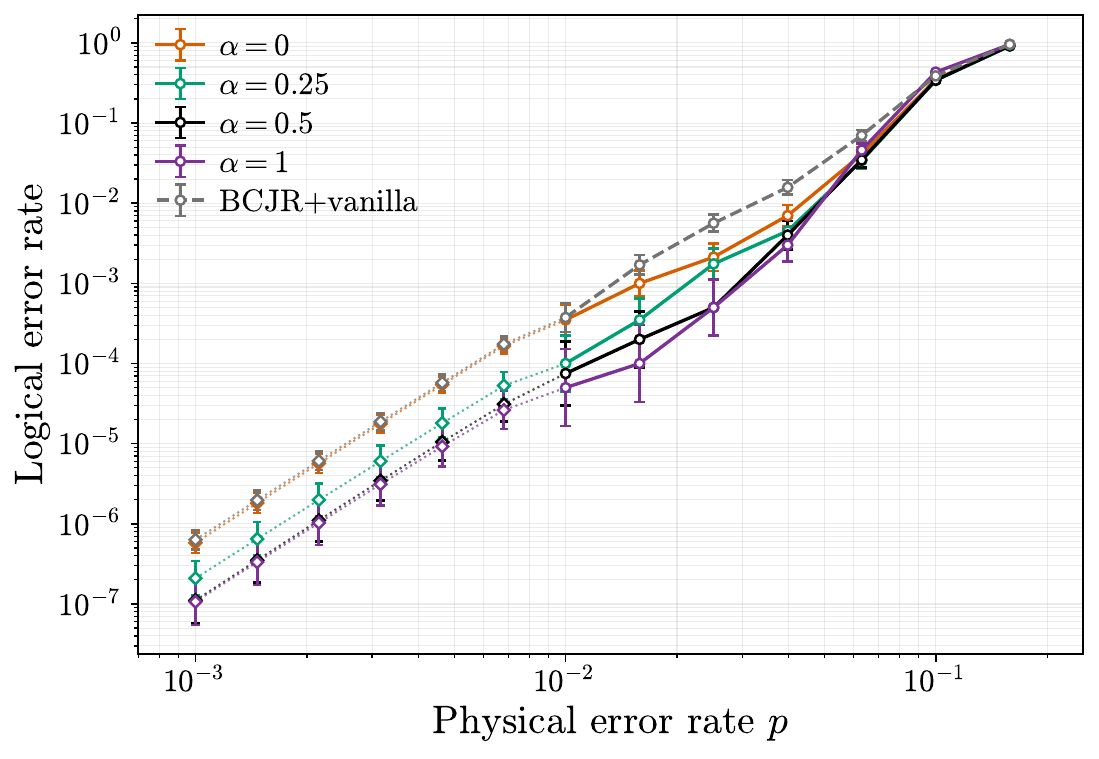}
        \caption{Logical error rate for different targeted fractions $\alpha$. Circles show direct Monte Carlo estimates and diamonds show the low-$p$ reconstruction described in \Cref{sec:exp:metrics}.}
        \label{fig:expII-stageCler}
    \end{subfigure}
    \hfill
    \begin{subfigure}[t]{0.48\textwidth}
        \centering
        \includegraphics[width=\linewidth]{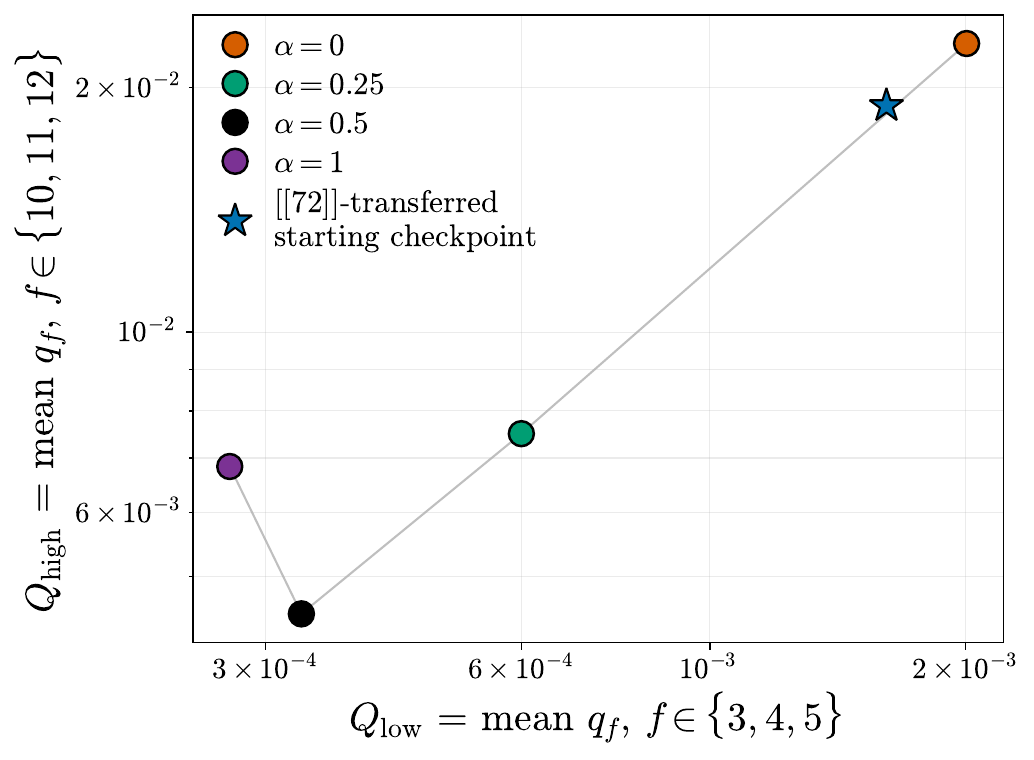}
        \caption{Mean conditional failure probability over the low-weight set $f\in\{3,4,5\}$ and the higher-weight set $f\in\{10,11,12\}$.}
        \label{fig:expII-stageCplane}
    \end{subfigure}
    \caption{Effect of mixing targeted and channel-matched training on the learned decoder's performance on $[[200,10,10]]$.}
    \label{fig:expII-stageC}
\end{figure}

\paragraph{Mixing targeted and channel-matched training.}
Finally, we vary the targeted fraction $\alpha$ in $D_\alpha$. \Cref{fig:expII-stageCler} shows that increasing the targeted contribution progressively improves the low-$p$ LER. However, fully targeted training ($\alpha=1$) begins to lose performance at higher physical error rates. This tradeoff is also visible in \Cref{fig:expII-stageCplane}, which compares
the average failure probabilities at low and higher fault weights. Moving away from $\alpha=0$ substantially improves the low-weight errors, while
stronger targeting eventually begins to sacrifice performance at larger fault weights. $\alpha=0.5$ provides the best balance between these two regimes: it retains most of the low-weight improvement while
avoiding the larger high-weight degradation observed for $\alpha=1$. 

\subsection{Experiment III: Cross-code transfer}
\begin{figure}[!htbp]
    \centering

    \begin{subfigure}[t]{0.48\linewidth}
        \centering
        \includegraphics[width=\linewidth]{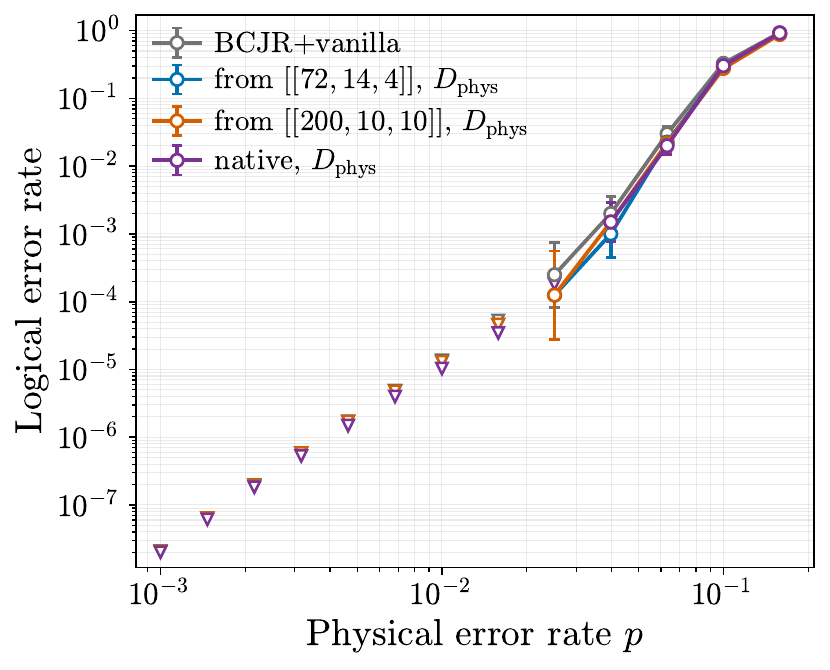}
        \caption{Transfer to $[[144,12,11]]$ under $D_{\rm phys}$ training.}
        \label{fig:transfer144-phys}
    \end{subfigure}
    \hfill
    \begin{subfigure}[t]{0.48\linewidth}
        \centering
        \includegraphics[width=\linewidth]{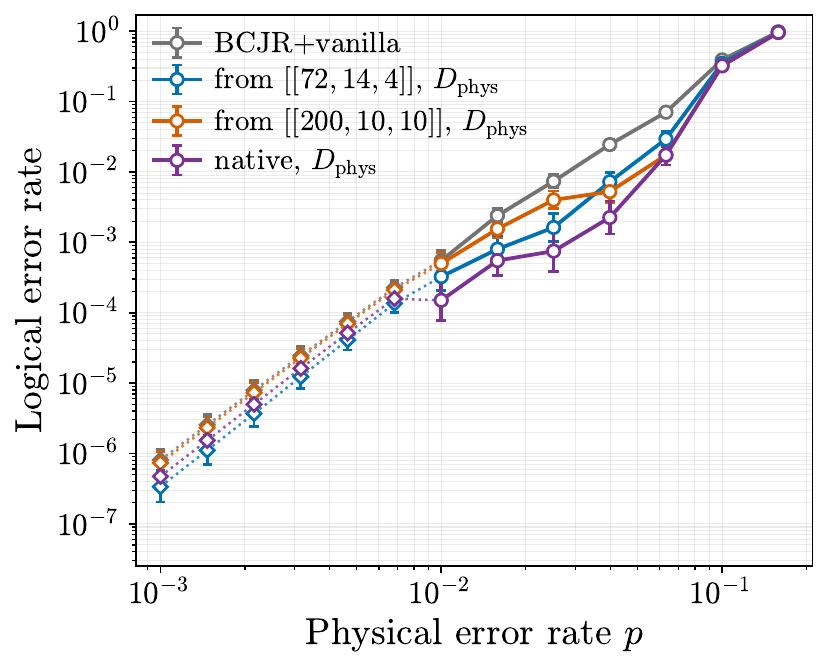}
        \caption{
        Transfer to $[[250,10,15]]$ under $D_{\rm phys}$ training.
        }
        \label{fig:transfer250-phys}
    \end{subfigure}
    \caption{
    Cross-code transfer under $D_{\rm phys}$ training distribution. Models trained on $[[72,14,4]]$ and $[[200,10,10]]$ are applied directly to the target codes and compared with native $D_{\rm phys}$ training. The $[[144,12,11]]$ target includes both smaller-to-larger and larger-to-smaller transfer, while the $[[250,10,15]]$ target tests transfer to a larger instance. Circles show direct Monte Carlo estimates and diamonds
    show the low-$p$ reconstruction described in \Cref{sec:exp:metrics}.
    }
    \label{fig:transfer-phys}
\end{figure}

We first examine cross-code transfer under the common $D_{\rm phys}$ training distribution. As shown in \Cref{fig:transfer-phys}, models trained on one QT instances can be applied directly to a different code without retraining. For the $[[144,12,11]]$ target, the models transferred from both $[[72,14,4]]$ and $[[200,10,10]]$ remain close to the natively trained model across the resolved physical error rates. In particular, the $200\!\to\!144$ result demonstrates transfer in the larger-to-smaller direction with no observable loss in performance. The $[[250,10,15]]$ target provides a more discriminating transfer test. Both the $[[72,14,4]]$- and $[[200,10,10]]$-trained models remain competitive when applied directly to $[[250,10,15]]$ without retraining. Together, the two targets show that the learned global message passing rule can be reused across code sizes in both the smaller-to-larger and larger-to-smaller directions. This behavior is consistent with previous observations for transferable GNN decoders such as Astra \cite{maan2025astra}, where shared message passing rules learned on smaller codes can remain effective on larger instances.

\begin{figure}[!htbp]
     \centering
     \includegraphics[width=0.5\linewidth]{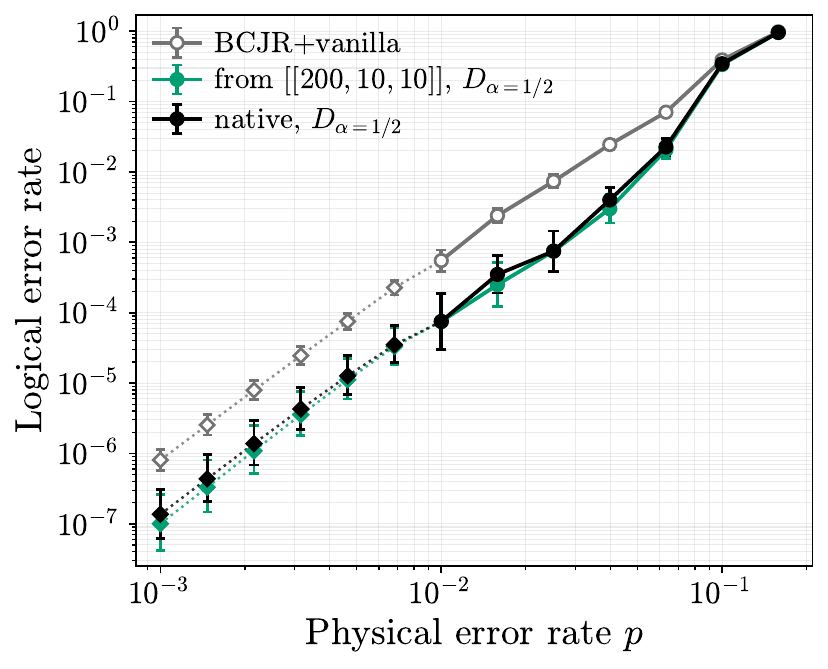}
     \caption{Transfer under mixed $D_{\alpha=1/2}$ training from $[[200,10,10]]$ to the $[[250,10,15]]$ target. Circles show direct Monte Carlo estimates and diamonds show
    the low-$p$ reconstruction described in \Cref{sec:exp:metrics}.}
     \label{fig:transfer250-mixed}
 \end{figure}

 We next test whether the improvement obtained from the mixed training distribution also transfers. \Cref{fig:transfer250-mixed} compares the $[[200,10,10]]$ model trained with $D_{\alpha=1/2}$ against a model trained natively on $[[250,10,15]]$ using $D_{\alpha=1/2}$. The transferred model matches, and at several physical error rates slightly outperforms, the model trained natively on $[[250,10,15]]$ with mixed training. Thus, transferring the learned global update from the smaller instance incurs no observable performance loss in this experiment. 
 
\subsection{Experiment IV: Robustness to biased noise}
\begin{figure}[!htbp]
    \centering
    \begin{subfigure}[t]{0.48\linewidth}
        \centering
        \includegraphics[width=\linewidth]{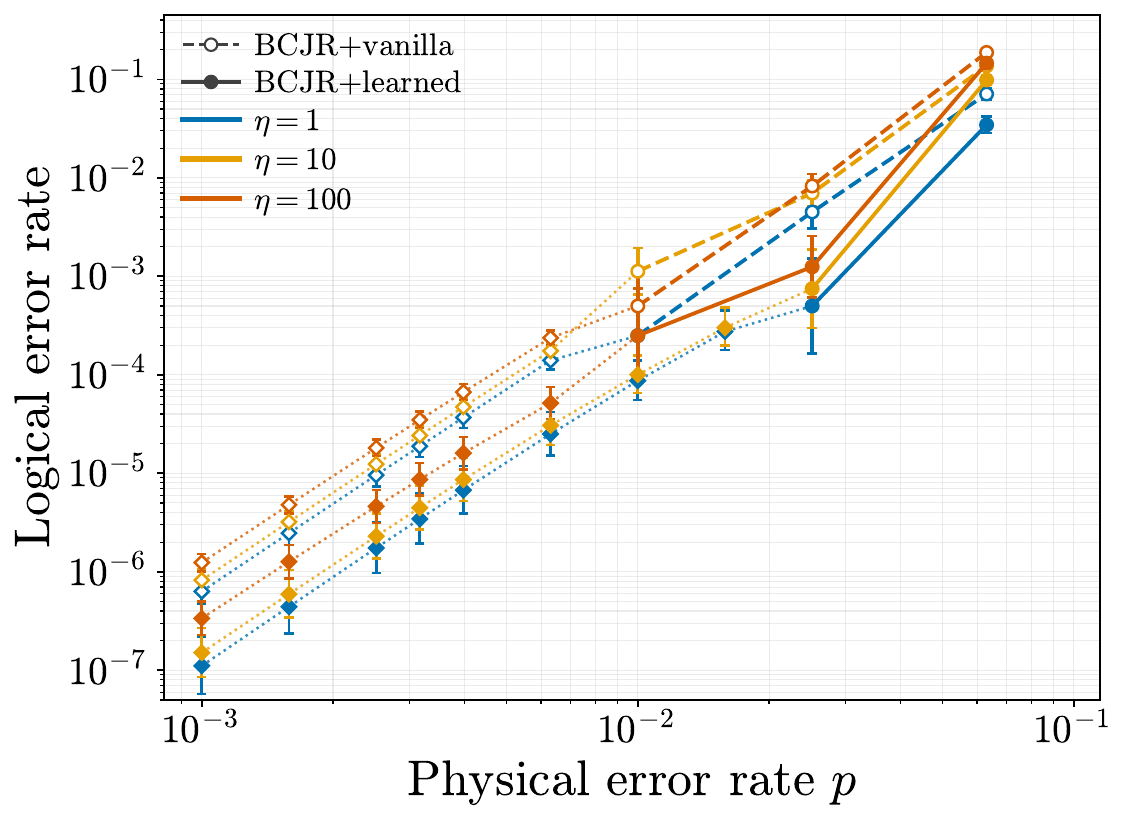}
    \caption{Logical error rate under biased Pauli noise. For clarity, only $\eta\in\{1,10,100\}$ are shown. Circles show direct Monte Carlo estimates where available, while diamonds show the low-$p$ reconstruction of \Cref{sec:exp:metrics}. Bars are Wilson $90\%$ intervals.}
    \label{fig:biased-ler}
    \end{subfigure}
    \hfill
    \begin{subfigure}[t]{0.48\linewidth}
        \centering
        \includegraphics[width=\linewidth]{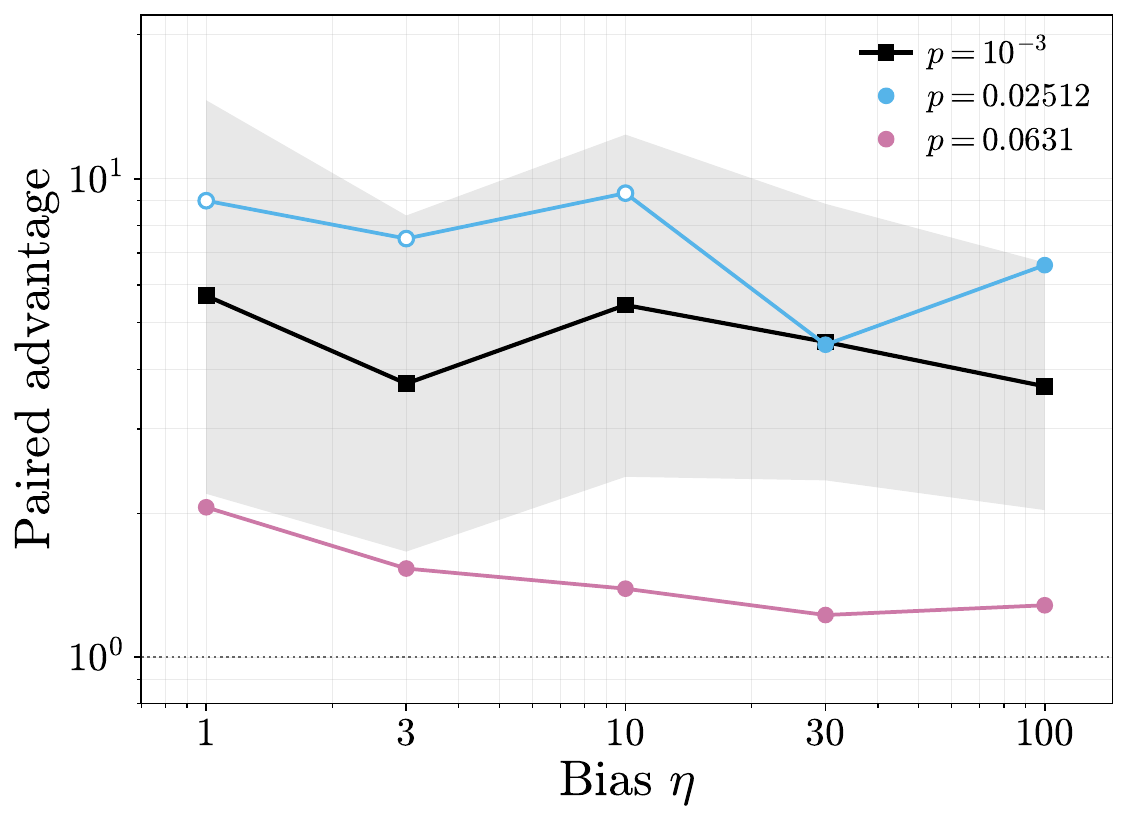}
    \caption{Paired advantage as a function of the bias parameter $\eta\in\{1,3,10,30,100\}$. The black curve shows the low-$p$ reconstructed estimate at $p=10^{-3}$, with the shaded
    region giving a conservative uncertainty range obtained from the individual Wilson $90\%$ intervals. The colored curves show direct Monte
    Carlo estimates at higher physical error rates.}
    \label{fig:biased-adv}
    \end{subfigure}
    \caption{Robustness to biased Pauli noise on the $[[200,10,10]]$ code.}
    \label{fig:biased-robustness}
\end{figure}

\Cref{fig:biased-ler} shows that the improvement from the fixed mixed-trained decoder persists as the Pauli noise becomes strongly $Z$-biased. For visual clarity, we show $\eta \in \{1,10,100\}$ in the LER curves. BCJR+learned continues to outperform BCJR+vanilla throughout the entire evaluated physical-error-rate regime. 

\Cref{fig:biased-adv} summarizes the full bias sweep $\eta\in\{1,3,10,30,100\}$ using the paired ratio of vanilla to learned failures. At $p=10^{-3}$, the estimated advantage remains between $3.7\times$ and $5.7\times$ across all five bias values. Even under the conservative uncertainty bounds shown in the figure, the lower edge remains above one for every $\eta$. At higher physical error rates the advantage decreases with increasing bias, but does not disappear over the evaluated range. Thus, the learned global update is not completely insensitive to the noise model, but its improvement in the low-error regime remains robust under substantial Pauli bias. This provides evidence that the mixed-trained decoder
has not simply specialized to the depolarizing channel.

\subsection{Experiment V: Decoder benchmark}
\begin{figure}[!htbp]
    \centering

    \begin{subfigure}[t]{0.48\textwidth}
        \centering
        \includegraphics[width=\linewidth]{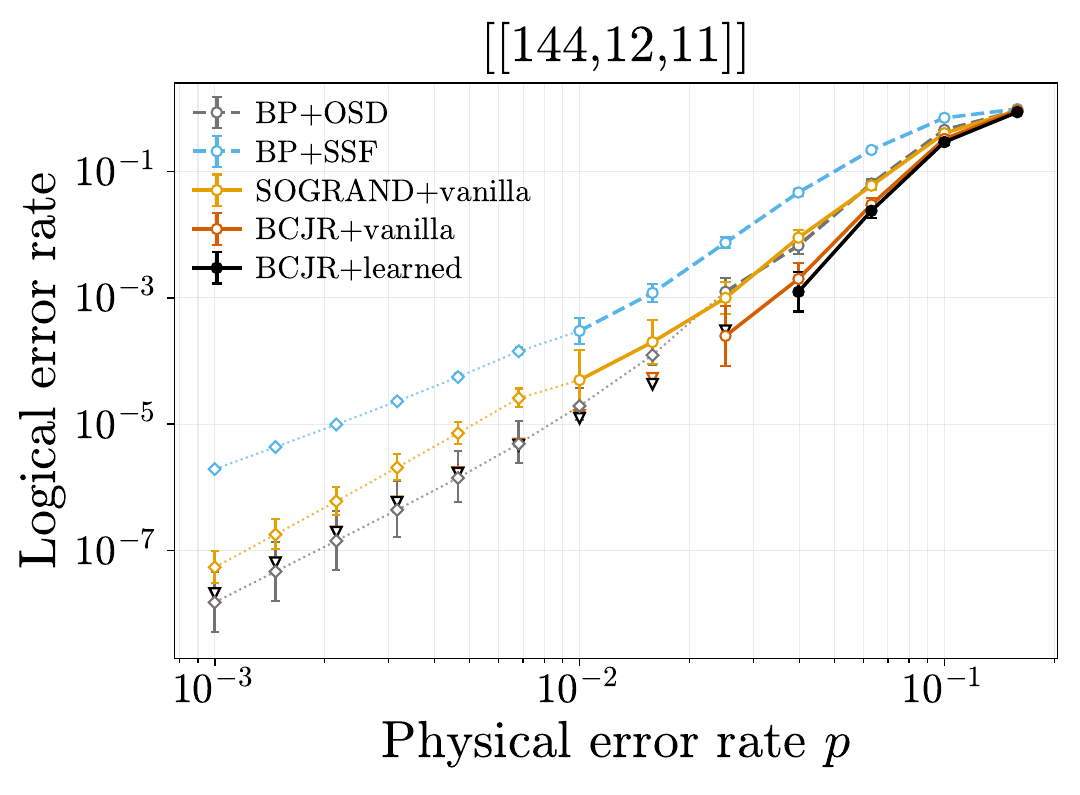}
        \caption{$[[144,12,11]]$.}
        \label{fig:benchmark144}
    \end{subfigure}
    \hfill
    \begin{subfigure}[t]{0.48\textwidth}
        \centering
        \includegraphics[width=\linewidth]{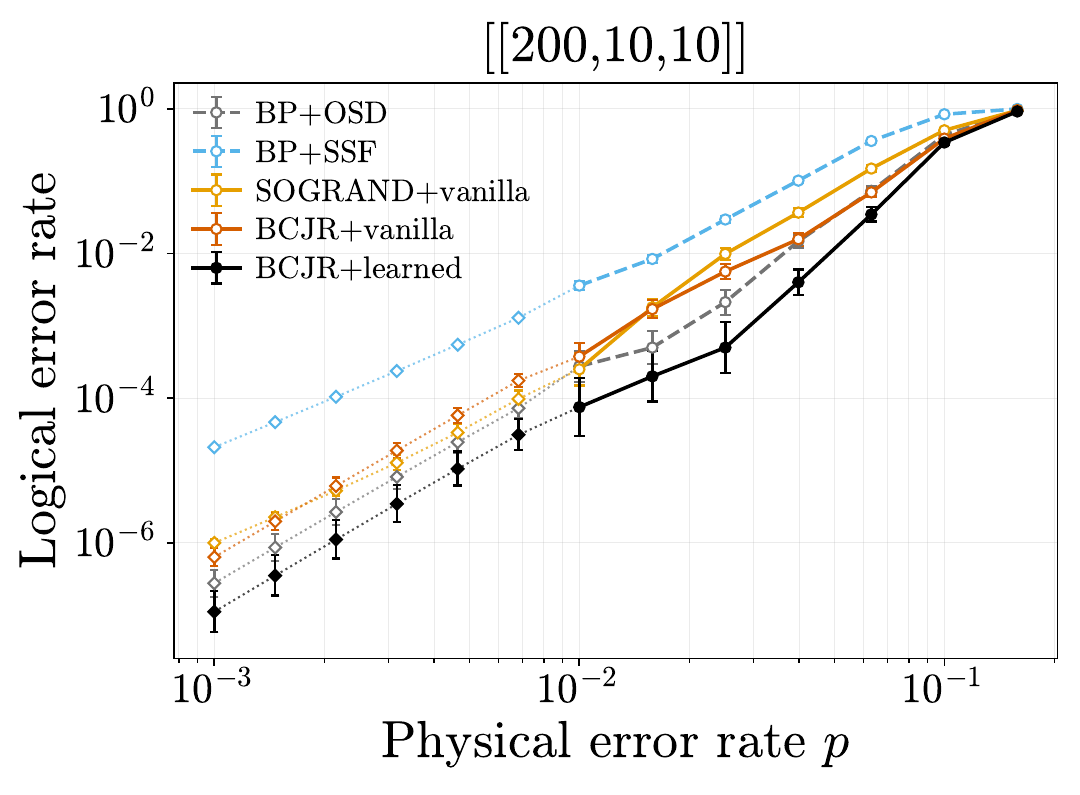}
        \caption{$[[200,10,10]]$.}
        \label{fig:benchmark200}
    \end{subfigure}

    \vspace{3mm}

    \begin{subfigure}[t]{0.48\textwidth}
        \centering
        \includegraphics[width=\linewidth]{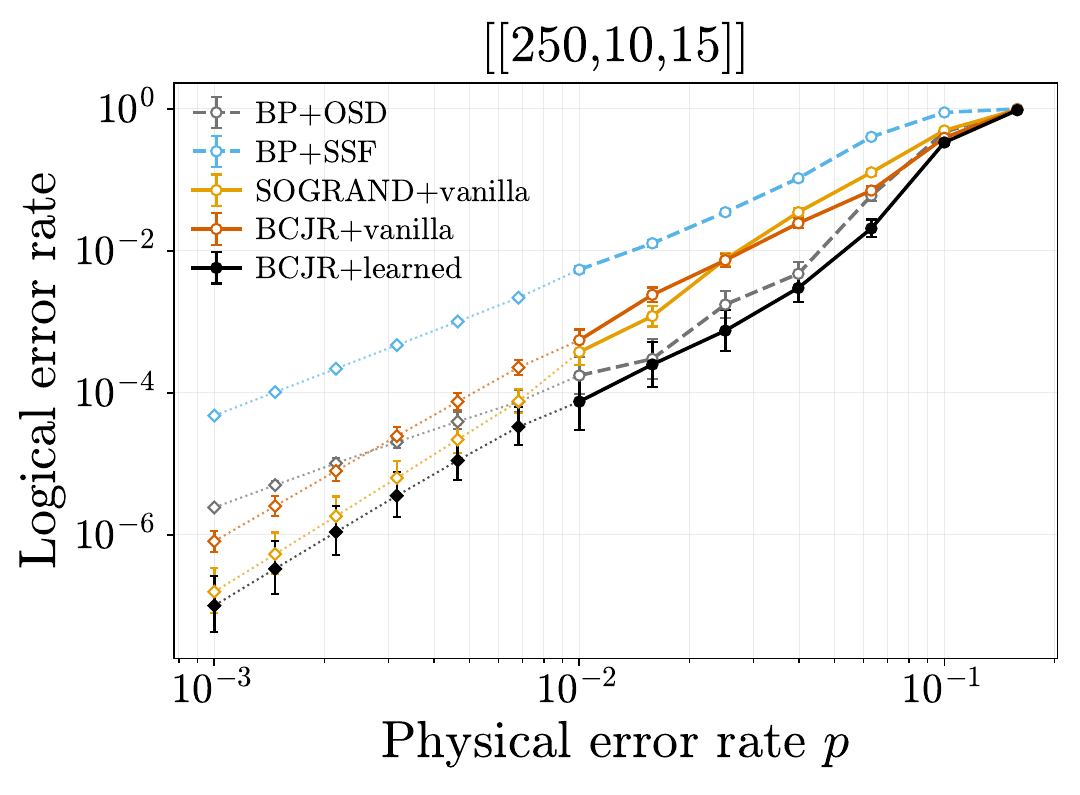}
        \caption{$[[250,10,15]]$.}
        \label{fig:benchmark250}
    \end{subfigure}

    \caption{Decoder benchmark on the three principal QT instances. Circles show direct Monte Carlo estimates and diamonds show the low-$p$
    reconstruction described in \Cref{sec:exp:metrics}.}
    \label{fig:benchmark}
\end{figure}

\Cref{fig:benchmark} compares our final BCJR+learned decoder with BP+OSD, BP+SSF, SOGRAND+vanilla, and BCJR+vanilla on the three principal QT instances. The generalized-check decoders are consistently competitive with the conventional baselines, and BCJR+learned gives the strongest overall performance on the $[[200,10,10]]$ and $[[250,10,15]]$ codes. On $[[144,12,11]]$, BCJR+learned remains close to the already strong BCJR+vanilla decoder. 

SOGRAND+vanilla generally improves over the BP-based baselines but does not match the exact BCJR decoders over much of the evaluated range. BP+SSF is the weakest baseline on these particular finite-length QT codes. Overall, the benchmark shows that the combination of generalized-check decoding and learned global message passing is competitive across the tested codes, while the additional benefit from learning depends on how much room the vanilla decoder leaves for improvement.

\section{Conclusion}\label{sec:conclusion}
We introduced a learned generalized-check decoder for quantum Tanner codes that keeps the local component decoder fixed and learns only the global message passing between components. With baseline-equivalent initialization, the untrained model exactly reproduces the vanilla generalized-check decoder, providing a controlled way to study the effect of learning the global message passing. 

Our results show that the benefit of learning depends on both the code instance and the training distribution. When the vanilla generalized-check decoder already has strong performance, learning provides little additional gain. On instances with more room for improvement, however, the learned global update reduces the logical error rate. We further find that training directly from the physical-error-rate distribution does not necessarily emphasize the low fault weights that dominate the low-error regimes. Fault-weight-aware sampling substantially improves performance at the low fault weights where the decoder first begins to fail, and failure-guided mining provides an additional gain. Mixing targeted low-fault and mined samples with ordinary physical-channel samples then provides a better tradeoff between low-weight improvement and performance at higher physical error rates. The learned global message passing can also be transferred to different QT instances without retraining. In addition, the final mixed-trained decoder retains its advantage under substantial $Z$-biased Pauli noise, providing evidence that the learned update is not specialized only to the symmetric depolarizing channel.

The present study is limited to code-capacity i.i.d.\ depolarizing noise and a finite set of QT instances. An important next step is to evaluate the method under phenomenological or circuit-level noise, where syndrome measurements are themselves noisy. It would also be useful to better understand which properties of the source and target codes determine transfer quality. Finally, the mixed training strategy with fault-weight-aware and failure-guided mining may be useful for other learned qLDPC decoders.

\bibliographystyle{plain}
\bibliography{reference}

\end{document}